\documentclass[twocolumn,aps,superscriptaddress,nofootinbib,floatfix]{revtex4-2}
\usepackage{amsfonts}
\usepackage{amsmath}
\usepackage{float}
\usepackage{placeins}
\usepackage{graphicx}
\usepackage[hidelinks]{hyperref}
\usepackage{xcolor,amsmath,amssymb,bm}
\usepackage{tensor}
\usepackage{lipsum}
\usepackage{comment}
\usepackage[normalem]{ulem} 
\renewcommand{\sout}{\bgroup \color{black} \ULdepth=-.5ex \ULset}

\newcommand{\mycomment}[1]{}

\def\blfootnote{\xdef\@thefnmark{}\@footnotetext}

\newcommand{\beq}{\begin{equation}}
\newcommand{\eeq}{\end{equation}}
\newcommand{\bea}{\begin{eqnarray}}
\newcommand{\eea}{\end{eqnarray}}
\newcommand{\ltsim}{\raisebox{-4pt}{$\,\stackrel{\textstyle <}{\sim}\,$}}
\newcommand{\gtsim}{\raisebox{-4pt}{$\,\stackrel{\textstyle >}{\sim}\,$}}

\begin{document}

\title{Singlet-octet transitions of heavy quark-antiquark pairs in the evolving glasma}

\author{Binu Muraleedharan Nair}
\email{binu.muraleedharannair@phd.unict.it}
\affiliation{Department of Physics and Astronomy, University of Catania, Via S. Sofia 64, 1-95125 Catania, Italy}
\affiliation{SUBATECH, IMT Atlantique, Nantes Université, CNRS/IN2P3, Nantes, 44307, France}

\author{Gabriele Parisi}
\email{gabriele.g.parisi@jyu.fi}
\affiliation{Department of Physics, University of Jyväskylä, P.O. Box 35, 40014 University of Jyväskylä, Finland}
\affiliation{Helsinki Institute of Physics, P.O. Box 64, 00014 University of Helsinki, Finland}

\author{Joerg Aichelin}
\email{aichelin@subatech.in2p3.fr}
\affiliation{SUBATECH, IMT Atlantique, Nantes Université, CNRS/IN2P3, Nantes, 44307, France}

\author{Pol Bernard Gossiaux}
\email{Pol-Bernard.Gossiaux@subatech.in2p3.fr}
\affiliation{SUBATECH, IMT Atlantique, Nantes Université, CNRS/IN2P3, Nantes, 44307, France}

\author{Vincenzo Greco}
\email{vincenzo.greco@dfa.unict.it}
\affiliation{Department of Physics and Astronomy, University of Catania, Via S. Sofia 64, 1-95125 Catania, Italy}
\affiliation{Laboratori Nazionali del Sud, INFN-LNS, Via S. Sofia 62, I-95123 Catania, Italy}

\author{Marco Ruggieri}
\email{marco.ruggieri@dfa.unict.it}
\affiliation{Department of Physics and Astronomy, University of Catania, Via S. Sofia 64, 1-95125 Catania, Italy}
\affiliation{INFN-Sezione di Catania, Via S. Sofia 64, I-95123 Catania, Italy}

\date{\today}

\begin{abstract}

We study, by using an Open-Quantum-Systems  approach, the time evolution of the density matrix of a heavy quark-antiquark pair immersed in the early stage of high energy nuclear collisions. The early stage is described in terms of an SU(3) 
evolving glasma, dominated by out-of-equilibrium gluon fields. We derive the evolution equations for 
the density matrix elements of
a static quark-antiquark pair in the color space,
restricting ourselves to the non-relativistic limit. 
We find that the evolution of the density operator
is driven by the 
coupling of the color-electric dipole moment of the pair to the
fluctuations of the chromoelectric fields in the gluonic bulk.
In particular, the interaction with the evolving glasma induces 
transitions between the singlet and octet color sectors of the heavy-quark 
pair, giving rise to a dynamical interplay 
between color dissociation ($S\to O$) and color neutralization ($O\to S$). 
The work provides insights into the dynamics of singlet-octet transitions of heavy quarks in glasma which may help in better understanding the results on the subsequent phases of the matter.

\end{abstract}

\maketitle

\section{Introduction}

\label{sec:intro}



Relativistic heavy-ion collisions, conducted at the Relativistic Heavy Ion Collider (RHIC) at Brookhaven National Laboratory and at the Large Hadron Collider (LHC) at CERN, offer a unique environment for exploring Quantum Chromodynamics (QCD) under extreme temperature and density conditions. Over the past few decades, experimental results have provided strong evidence for the formation of a new state of matter — the Quark-Gluon Plasma (QGP) — which emerges within roughly 1 fm/c after the collision, where quarks and gluons behave collectively as a hydrodynamic fluid \cite{heinz2000evidence}. These facilities also enable measurements in smaller systems, such as proton–proton (pp) and proton–nucleus (pA) collisions \cite{dusling2016novel,greif2019importance}, which have surprisingly exhibited features similar to those seen in heavy-ion collisions. Although hydrodynamic models have been notably successful in reproducing observables in such small systems, their applicability becomes questionable as the size of the system shrinks and spatial gradients grow \cite{kurkela2019flow}. 

It is therefore important to understand the evolution of the earliest stages of the collision ($\lesssim 1$ fm/c), dominated by a highly occupied gluonic medium. In particular, during the first $\sim 0.4$ fm/c after the impact, the system is expected to be far from equilibrium and characterized by strong, coherent chromo-electromagnetic fields, whose dynamics controls the initial momentum-space anisotropies and sets the stage for the later emergence of collective phenomena. This non-equilibrium system is called the \textit{glasma} and is described within the Color Glass Condensate (CGC) framework. 


\mycomment{Understanding elliptic anisotropic emission in pA collisions likely requires accounting for both initial-state intrinsic momentum correlations and a hydrodynamic-like anisotropic expansion \cite{zhao20233d,nugara2025far}.}

In this context, heavy quarks serve as valuable probes of the medium created in high-energy nuclear collisions, providing insights into both the pre-equilibrium stage and the thermalized QGP \cite{PhysRevD.98.094024,PhysRevLett.113.232301,SUN2019134933}. Their formation time is significantly shorter than that of light quarks and can be estimated as $\tau_{\text{form}} \approx 1/2m$, where $m$ is the heavy-quark mass, yielding $\tau_{\text{form}} \lesssim$ 0.1 fm/c for charm and beauty quarks. Because they are produced very quickly after the collision, heavy quarks can traverse the evolving glasma fields and act as probes of their evolution. Recent papers \cite{PhysRevLett.134.172301, mrowczynski2018heavy, Parisi:2026uhh} have shown that the very early stages of a relativistic heavy ion collision have a sizable impact on the heavy quark spectra and anisotropies. As the system of heavy quarks is constantly interacting with the surrounding medium created after the collision, an appropriate
framework to describe the non-equilibrium evolution of quarkonia is needed. The Open Quantum Systems (OQS) approach \cite{rivas2012open} is a good prescription to study the evolution of such objects, and several studies have been made on the quarkonium dynamics in QGP using the OQS framework \cite{Brambilla:2020qwo,Brambilla:2023hkw,yao2021open}.

The purpose of this paper is the study of the evolution of heavy quark-antiquark ($Q\bar{Q}$) pairs in the glasma medium. We accomplish this by adapting the OQS formalism from the aforementioned papers to the highly energetic gluonic fields that dominate the initial stage of ultrarelativistic nuclear collisions. In our framework we couple the color-singlet and the color-octet components of the density operator to the fluctuations of the gluon fields in the gluonic environment: in this way we are able to describe and quantify both color dissociation (singlet-to-octet) and color neutralization (octet-to-singlet transitions).

The article has been organized as follows: in Section \ref{sec:EVGlasma} we discuss how glasma is modeled, from the generation of color charges for the proton and nucleus involved in the collision, to the initialisation and evolution of chromoelectric fields in the medium. Section \ref{sec:HQGlasma} focuses on how the heavy quarks (system) interact with the glasma (environment) in the OQS framework. We begin with a two-level toy model, which is further developed using QCD singlet and octet states. We then derive the evolution equations for the diagonal components $\rho_{SS}$ and $\rho_{OO}$ of the density matrix of the system. In Section \ref{sec:Results} we present our results on the evolution of $\rho_{OO}$ and compare them with the results in the existing literature. Finally, we draw our conclusions in Section \ref{sec:Conclusions}.

In this article we adopt natural units, setting $k_B=c=\hbar=1$. 

\section{The evolving glasma}
\label{sec:EVGlasma}

In this section, we describe the theoretical framework and numerical setup employed to model the glasma fields. We first discuss the generation of color charge distributions within the MV model, including the implementation of subnucleonic fluctuations and the determination of the saturation scale. We then introduce the glasma gauge fields and derive their classical equations of motion in Milne coordinates within the Hamiltonian formalism. Finally, we present the lattice discretization adopted for the numerical evolution of the glasma fields.

\subsection{Color charge generation in p and A}
We use the McLerran-Venugopalan (MV) model \cite{PhysRevD.49.2233} to generate the sources of the initial gluon fields. According to this model, the large Bjorken-$x$ color sources are randomly distributed on an infinitely thin color sheet. The color charge densities are represented by random variables $\rho^a$ subject to the following constraints:
\begin{align}
    \left\langle \rho^{a}(\bold x_\perp) \right\rangle &= 0, \\
    \left\langle \rho^{a}(\bold x_\perp)\rho^{b}(\bold y_\perp) \right\rangle &= g^2\mu^2 \delta^{ab}\delta^{(2)}(\bold x_\perp-\bold y_\perp),
\label{eqn:variance_MVmodel}
\end{align}
where $g=2$ is the coupling constant and $\mu$ is the MV parameter, which describes the number density of color charges per unit area in the transverse plane. 
\mycomment{In this work, in order to depict nuclei with finite longitudinal extent,
\textcolor{red}{A few words on how/why multiple sheets are used instead of single sheet}
\textcolor{purple}{GP: Check page 65 in my PhD thesis: 2601.13076, the ultrarelativistic limit of the MV model is actually obtained by stacking infinite sheets, which is a different system than a single sheet due to reasons of normal ordering.}
}

For the purposes of our study, a spatially homogeneous color charge density provides a reasonable approximation for large-$A$ nuclei within the MV model. For the proton, however, a more refined description is required to account for fluctuations at the subnucleonic scale. To this end, we model the proton as consisting of three localized regions of enhanced color charge density, commonly referred to as hotspots, whose centers are associated with the transverse positions of the three valence quarks. The color charge density is thus distributed around these centers, giving rise to a fluctuating transverse structure of the proton.
Following Ref.~\cite{schenke2020running}, we introduce the proton thickness function as
\begin{equation}
    T_p(\mathbf{x}_\perp) = \frac{1}{3}\sum_{i=1}^{3}\frac{1}{2\pi B_q}
    \exp\left[-\frac{(\mathbf{x}_\perp-\mathbf{x}_\perp^i)^2}{2B_q}\right],
    \label{eqn:proton_thickness}
\end{equation}
where $\mathbf{x}_\perp^i$, with $i=1,2,3$, denotes the transverse position of the center of the $i$-th hotspot. The factor $1/3$ ensures that the proton thickness function is normalized to unity when integrated over the entire transverse plane.
The hotspot centers are sampled independently from the Gaussian probability distribution
\begin{equation}
    T_{cq}(\mathbf{x}_\perp^i) = \frac{1}{2\pi B_{cq}}
    \exp\left[-\frac{(\mathbf{x}_\perp^i)^2}{2B_{cq}}\right],
    \label{eqn:gauss_dist}
\end{equation}
where $B_q$ controls the transverse width of the color charge distribution associated with each hotspot, while $B_{cq}$ determines the spatial spread of the hotspot centers within the proton. We adopt the parameter values $B_q=0.3\,\mathrm{GeV}^{-2}$ and $B_{cq}=4\,\mathrm{GeV}^{-2}$, following Ref.~\cite{mantysaari2016evidence}.

Within the Glauber--Gribov--Mueller (GGM) dipole framework~\cite{Mueller1990}, the saturation scale $Q_s$, which characterizes the transverse momentum scale at which nonlinear gluon interactions become significant, can be expressed in terms of the proton thickness function $T_p(\mathbf{x}_\perp)$ as
\begin{equation}
    Q_s^2(x,\mathbf{x}_\perp) = \frac{2\pi^2}{N_c}\alpha_s \cdot xg(x,Q_s^2) \cdot T_p(\mathbf{x}_\perp),
    \label{eqn:Qs_xg_Tp_A}
\end{equation}
where $\alpha_s=g^2/4\pi\simeq 0.3$ and $xg(x,Q^2)$ is the momentum-weighted integrated gluon distribution of the proton, with $x$ denoting the longitudinal momentum fraction carried by the gluon and $Q^2$ the squared factorization scale, related 
in the dipole model to the
inverse squared dipole size, $Q_s^2=2/R_s^2$ within our convention, 
where $R_s$ is the dipole size at which the scattering amplitude reaches $N(R_s)=1-\exp(-1/2)$. In general, 
Eq.~\eqref{eqn:Qs_xg_Tp_A} is a self-consistency equation and
has been implemented, for instance, in the IP-Glasma framework~\cite{schenke2020running}. 
For simplicity, in the present work we neglect this scale dependence 
and evaluate the gluon distribution at a fixed reference scale $Q_0^2$, 
hence  Eq.~\eqref{eqn:Qs_xg_Tp_A} becomes
\begin{equation}
    Q_s^2(x,\mathbf{x}_\perp) = \frac{2\pi^2}{N_c}\alpha_s \cdot xg(x,Q_0^2) \cdot T_p(\mathbf{x}_\perp),
    \label{eqn:Qs_xg_Tp}
\end{equation}
By virtue of Eq.~\eqref{eqn:Qs_xg_Tp}
we derive the MV parameter $\mu$ as
\begin{equation}
    g^2 \mu(x,\mathbf{x}_\perp) = cQ_s(x,\mathbf{x}_\perp),
    \label{eqn:Qs_mu}
\end{equation}
with $c = 1.25$~\cite{schenke2020running}. 

In principle, the gluon distribution $xg(x,Q^2)$ should be obtained by solving the DGLAP evolution equations, starting from a suitably parametrized initial distribution. In the present work, however, we adopt a simplified prescription in which the gluon distribution is evaluated at the fixed reference scale $Q_0^2=1.51\,\mathrm{GeV}^2$, using the parametrization~\cite{rezaeian2013analysis,schenke2020running}
\begin{equation}
    xg(x,Q_0^2) = A_g x^{-\lambda_g}(1-x)^{f_g},
    \label{eq:xg}
\end{equation}
with $A_g=2.308$, $\lambda_g=0.058$, and $f_g=5.6$. These parameters are determined from fits to HERA data~\cite{rezaeian2013analysis}. The use of a fixed factorization scale provides a reasonable approximation for our purposes, since the characteristic saturation momentum of the proton is of order $Q_s\sim 1\,\mathrm{GeV}$, corresponding to a scale comparable to $Q_0$. Nevertheless, this approximation neglects the modifications of the gluon distribution arising from DGLAP evolution away from the reference scale.
For typical proton--nucleus collisions at LHC energies, the relevant values of the longitudinal momentum fraction lie in the range $10^{-4}\lesssim x\lesssim 10^{-3}$~\cite{schenke2012event}. Throughout this work, we fix $x=10^{-4}$, which yields $xg(x,Q_0^2)\simeq 3.94$.

\subsection{Initial glasma fields}

Equipped with the 
color charges of the nucleus and the proton before the collision, one can now solve the Yang-Mills equations \cite{yang1954conservation} to obtain the color fields produced after the collision, 
\begin{equation}
    D_\mu F^{\mu \nu} = J^\nu,
\end{equation}
where $D_\mu = \partial_\mu-ig[A_\mu,\cdot\,]$ is the covariant derivative and $F^{\mu \nu} = \partial^\mu A^\nu - \partial^\nu A^\mu - ig[A^\mu , A^\nu]$ is the field strength tensor, with the gluon fields 
$A^\mu = \sum_a A^\mu_a t^a$ where $t^a$ are the generators of the SU(3)
group. Morevoer, $J^\mu$ is the color current generated by the color charges and is expressed as
\begin{equation}
    J^\nu = \delta^{\nu \pm} \rho^a(x^{\mp},x_\perp)t^a. 
\end{equation}
The choice of a covariant gauge and the conservation of the color current allow us to set $A^-=A^i=0$, where $i=x,y$. With these prescriptions, we can identify the only non-zero field component to be $A^+ \equiv \alpha$, which satisfies the Poisson equation
\begin{equation}
    -\Delta_\perp \alpha(\mathbf{x}_\perp) = \rho(\mathbf{x}_\perp),
\end{equation}
where $\Delta_\perp =\partial_x^2 + \partial_y^2$. 
The solution can be written as
\begin{equation}
    \alpha(\mathbf{x}_\perp) = -\frac{\rho(\mathbf{x}_\perp)}{\Delta_\perp-m^2},
    \label{eqn:FT_continuous_soln}
\end{equation}
where we introduced the infrared regulator $m=0.2$ GeV, close to the QCD scale $\Lambda_\text{QCD}$, which acts as a screening mass and sets color confinement on lengths above $1/m$.

The procedure described above is carried out independently for
each of the two colliding projectiles, protons or nuclei.
From the solutions of the Poisson equations,
the
corresponding gauge fields can be transformed from
the covariant gauge to the light-cone gauge by means
of Wilson lines,
\begin{align}
V_{A,B}^\dagger(x^\mp,\mathbf{x}_\perp)
&=
\mathcal{P}\exp\left[
ig\int_{-\infty}^{x^\mp} dz^\mp\,
\alpha_{A,B}(z^\mp,\mathbf{x}_\perp)
\right].\label{eq:gauge_fields_lightcpneLO_prima}
\end{align}
The transverse gauge fields associated with the
two projectiles are then given by
\begin{align}
\alpha_{A,B}^i(x^\mp,\mathbf{x}_\perp)
&=
\frac{i}{g}
V_{A,B}(x^\mp,\mathbf{x}_\perp)
\partial^i V_{A,B}^\dagger(x^\mp,\mathbf{x}_\perp).
\label{eq:gauge_fields_lightcpneLO}
\end{align}
These fields are transverse pure-gauge configurations. Then, immediately after the collision, the non-Abelian interaction between
the two Color Glass Condensates generates the glasma fields in the
forward light cone. In particular, the gauge fields at $\tau=0^+$
are then determined from those in Eq.~\eqref{eq:gauge_fields_lightcpneLO}
by matching them across the light-cone sheets. The matching conditions
are obtained by requiring the absence of unphysical singularities
in the Yang--Mills equations at the collision point (see Ref.~\cite{schenke2020running} for details).
In the boost-invariant approximation, where the
colliding nuclei are treated as infinitesimally thin sheets, the
initial glasma color electric and magnetic fields are purely longitudinal.

The transverse gauge fields are 
\begin{equation}
A^i = \alpha_A^i + \alpha_B^i,
\label{eq:SOMMAcampi}
\end{equation}
and $A_\eta=0$, which generate longitudinal chromoelectric
and chromomagnetic fields given by
\begin{align}
E^{\eta}
&= -ig \sum_{i=x,y}
\left[\alpha_A^i,\alpha_B^i\right],
\\
B^{\eta}
&= ig\left(
\left[\alpha_A^x,\alpha_B^y\right]
+
\left[\alpha_B^x,\alpha_A^y\right]
\right).
\end{align}
Here, $\alpha_A^i$ and $\alpha_B^i$ denote the transverse pure-gauge
fields associated with the two incoming nuclei
computed via Eq.~\eqref{eq:gauge_fields_lightcpneLO}. The longitudinal fields arise entirely from the non-Abelian
interaction between the two incoming gauge fields, as reflected
by the commutators in the expressions above. Their detailed
spatial structure depends on the specific realization of the
color charge distributions inside the colliding nuclei, while
their general commutator structure follows directly from the
Yang--Mills equations and the matching conditions across the
light-cone sheets. These initial fields provide the starting
point for the subsequent real-time evolution of the glasma.

\subsection{Hamiltonian evolution of the Yang-Mills fields}

We now describe the time evolution of the initialized fields. 
The Hamilton equations of motion of classical Yang–Mills theory 
relate the time evolution of the gauge fields $A_\mu$ 
to their canonically conjugate chromoelectric 
fields $E^\mu$ as ($\mu=i,\eta$)
\begin{equation}
    E^{ai}=\tau \partial_\tau A_i^a, \quad E^{a\eta} = \frac{1}{\tau}\partial_\tau A_\eta^a.
    \label{eqn:Hamil_EOM_CYM}
\end{equation}
Moreover,
the proper-time evolution of the chromoelectric fields
is governed by the Yang--Mills equations in Milne
coordinates, which read
\begin{align}
\partial_\tau E^{ai}
&=
\tau (D_j F_{ji})^a
+
\frac{1}{\tau}(D_\eta F_{\eta i})^a, \label{eq:YM_eqs_Milnecoords_1}
\\
\partial_\tau E^{a\eta}
&=
\frac{1}{\tau}(D_i F_{i\eta})^a,
\label{eq:YM_eqs_Milnecoords_2}
\end{align}
where $i,j=x,y$ denote the transverse spatial
directions and $D_\mu$ is the gauge-covariant
derivative in the adjoint representation,
\begin{equation}
D_\mu^{ab}
=
\delta^{ab}\partial_\mu
+
g f^{acb}A_\mu^c.
\end{equation}

\subsection{Gauge-covariant lattice formulation of Yang–Mills dynamics}

In our work,
we adopt the standard lattice formulation of
Yang--Mills theory in terms of gauge links and
plaquettes, which preserves local gauge invariance
at finite lattice spacing.
We discretize the transverse plane on a square lattice
with $N_\perp \times N_\perp$ sites, transverse extent
$L_\perp$, and lattice spacing $a_\perp=L_\perp/N_\perp$.
In the original MV model, the color charges of each
incoming projectile are localized on an infinitesimally
thin sheet. To account for the non-Abelian ordering
of color sources along the longitudinal direction,
we adopt the generalized MV model, in which the
color charge distribution is represented by $N_s$
independent longitudinal sheets.

The color charge densities on the lattice are sampled
from Gaussian distributions with vanishing mean and
two-point correlations given by
\begin{align}
\left\langle
\rho_{n,\mathbf{x}}^a
\rho_{m,\mathbf{y}}^b
\right\rangle
&=
\frac{g^2\mu^2}{N_s a_\perp^2}
\delta_{nm}\delta^{ab}\delta_{\mathbf{x}\mathbf{y}},
\label{eq:discteret_variance}
\end{align}
which is the discretized version of
Eq.~\eqref{eqn:variance_MVmodel}.
In Eq.~\eqref{eq:discteret_variance}
$a,b=1,\ldots,N_c^2-1$ are color indices,
$n,m=1,\ldots,N_s$ label the longitudinal sheets,
and $\mathbf{x},\mathbf{y}$ denote transverse lattice sites.
The color charge distributions are generated
independently for the two incoming projectiles.

For each longitudinal sheet and color component,
we discretize the regularized Poisson equation
introduced in Eq.~\eqref{eqn:FT_continuous_soln}
in momentum space, namely
\begin{equation}
    (\tilde{k}_\perp^2+m^2)
    \tilde{\alpha}^a_{n,\mathbf{k}}
    = \tilde{\rho}^a_{n,\mathbf{k}},
\end{equation}
where the squared lattice momentum, arising from 
the discretization of the transverse Laplacian, is given by
\begin{equation}
    \tilde{k}_\perp^2
    = \sum_{i=x,y}
    \left(\frac{2}{a_\perp}\right)^2
    \sin^2\left(\frac{k_i a_\perp}{2}\right).
\end{equation}
The solution in momentum space is therefore
\begin{equation}
    \tilde{\alpha}^a_{n,\mathbf{k}}
    =
    \frac{\tilde{\rho}^a_{n,\mathbf{k}}}
    {\tilde{k}_\perp^2+m^2}.
    \label{eq:FTalphaSolution}
\end{equation}
Finally, the gauge potentials $\alpha^a_{n,\mathbf{x}}$
are obtained by applying the inverse discrete
Fourier transform.

We now construct the lattice counterparts
of the continuum Wilson lines and transverse gauge fields
introduced in Eqs.~\eqref{eq:gauge_fields_lightcpneLO_prima}
and \eqref{eq:gauge_fields_lightcpneLO}.
Once the gauge potentials $\alpha^a_{n,\mathbf{x}}$
have been determined, the Wilson lines associated
with the two incoming projectiles are constructed
as ordered products over the longitudinal sheets,
\begin{equation}
    V_{\mathbf{x}}^{\dagger\,A,B}
    =
    \prod_{n=1}^{N_s}
    \exp\left(
    ig\alpha_{n,\mathbf{x}}^{a\,A,B}t^a
    \right),
\end{equation}
where summation over the color index $a$ is implied.
The superscripts $A$ and $B$ label the two incoming
projectiles, which may be protons or nuclei.
The transverse gauge links associated with
the individual projectiles are then constructed
from their Wilson lines as
\begin{equation}
    U_{\mathbf{x},i}^{A,B}
    =
    V_{\mathbf{x}}^{A,B}
    V_{\mathbf{x}+\hat{i}}^{\dagger\,A,B},
\end{equation}
where $i=x,y$ and $\hat{i}$ denotes a displacement
by one lattice spacing along the corresponding
transverse direction. Periodic boundary conditions
are imposed at the transverse lattice boundaries.

In the continuum, the transverse gauge field
immediately after the collision is given by
Eq.~\eqref{eq:SOMMAcampi}.
On the lattice, however, this condition cannot
be implemented by simply multiplying the
corresponding gauge links, since the gauge
fields are non-Abelian matrices. Instead, the resulting gauge link after the collision at the position $\mathbf{x}$ in the transverse plane is determined by solving a set of $N_c^2-1$ equations \cite{krasnitz1999non},
\begin{equation}
    \mathrm{Tr}[t_a (U_{\mathbf{x},i}^A + U_{\mathbf{x},i}^B)(\mathbb{I}+U_{\mathbf{x},i})-{h.c.}] = 0,
    \label{eq:tot_gauge_link}
\end{equation}
\mycomment{--Prof. Ruggieri alternate tot gauge link description--
Instead, we reconstruct the transverse gauge
fields $A_i^A$ and $A_i^B$ from the gauge links
of the individual projectiles 
through the traceless anti-Hermitian
projection,
\begin{equation}
    A_i^{A,B}(\bm{x})
    =
    \frac{i}{2ga_\perp}
    \left[
    \mathcal U_{\bm{x},i}^{A,B}
    -\frac{\mathbb I}{N_c}
    \mathrm{Tr}~\mathcal U_{\bm{x},i}^{A,B}
    \right],
    \label{eq:extract_gauge_fields}
\end{equation}
where $\mathbb I$ denotes the identity matrix in $SU(3)$ and
\begin{equation}
\mathcal U_{\bm{x},i}^{A,B} = U_{\bm{x},i}^{A,B}
    -U_{\bm{x},i}^{\dagger\,A,B}.
\end{equation}
We then construct
the initial gauge link of the combined system as
\begin{equation}
    U_{\bm{x},i}(\tau=0^+)
    =
    \exp\left[
    -ig a_\perp
    \left(
    A_i^A(\bm{x})+A_i^B(\bm{x})
    \right)
    \right].
    \label{eq:tot_gauge_link}
\end{equation}
\textcolor{purple}{Devo ricontrollare: se Binu ha usato il 
codice di Parisi in Julia allora il gauge link iniziale è effettivamente
calcolato con le Kranstniz, OK si controlla dopo al massimo
si sostituisce}
}
where $a=1,2,...,N_c^2-1$. While (\ref{eq:tot_gauge_link}) has an exact solution for $N_c=2$ \cite{krasnitz1999non}, its solution for $N_c=3$ must be obtained numerically using an iterative procedure.

Having constructed the transverse gauge links
of the combined system, we complete the
initialization of the glasma by specifying
the chromoelectric fields at $\tau=0^+$. The initial chromoelectric fields on the lattice
are given by \cite{fukushima2012evolving}
\begin{align}
E_x &= E_y = 0 ,\\
E^{\eta} &= -\frac{i}{4ga_\perp^2}\sum_{i=x,y}\bigg[ (U_i(\mathbf{x}_\perp)-\mathbb{I})(U_i^{B,\dagger}(\mathbf{x}_\perp)- U_i^{A,\dagger}(\mathbf{x}_\perp)) \notag\\
    &+ (U_i^{\dagger}(\mathbf{x}_\perp-\hat{i})-\mathbb{I})(U_i^{B}(\mathbf{x}_\perp-\hat{i})-U_i^{A}(\mathbf{x}_\perp-\hat{i})) \notag \\
    &-h.c.   \bigg].
\end{align}

Having specified the initial conditions for the
glasma fields, we now describe their real-time
evolution on the lattice. The evolution equations for the gauge links
follow from their definition and the Hamiltonian
Yang--Mills equations in
Eqs.~\eqref{eqn:Hamil_EOM_CYM}-\eqref{eq:YM_eqs_Milnecoords_2}.
Numerically speaking, the evolution is performed using a
leapfrog integration scheme, in which the
chromoelectric fields and gauge links are
evaluated at staggered time steps, separated
by $\Delta\tau$. Consecutive updates of the
same variables are therefore separated by
$2\Delta\tau$.
At each iteration, the chromoelectric fields
are updated using the plaquettes constructed
from the gauge links, and the updated fields
are subsequently used to evolve the gauge links. Following
Ref.~\cite{fukushima2012evolving}, the evolution equations for the electric fields are the following:
\begin{align}
E^i(\tau') &= E^i(\tau - \Delta \tau) \notag\\
&\quad+ 2\Delta \tau \,
\frac{i}{2 g a_\eta^2 a_\perp \tau}
\Big[
U_{\eta i}(\tau)
+ U_{-\eta i}(\tau)
- ({h.c.})
\Big] \notag\\
&\quad+ 2\Delta \tau \,
\frac{i\tau}{2 g a_\perp^3}
\sum_{j\neq i}
\Big[
U_{ji}(\tau)
+ U_{-ji}(\tau)
- ({h.c.})
\Big],
\label{eq:lattice_electric_transverse}
\\
E^\eta(\tau') &= E^\eta(\tau-\Delta\tau) \notag\\
&\quad+ 2\Delta\tau\,
\frac{i}{2g a_\eta a_\perp^2\tau}
\sum_{j=x,y}
\Big[
U_{j\eta}(\tau)
+ U_{-j\eta}(\tau) \notag\\
&\qquad\qquad
- ({h.c.})
\Big],
\label{eq:lattice_electric_longitudinal}
\end{align}
where $\tau'=\tau+\Delta\tau$,
and $h.c.$ denotes the Hermitian conjugate
of the preceding plaquette terms.
Moreover, $a_\eta$ denotes the lattice spacing in
the space-time rapidity direction. The equations for the gauge link are instead  implemented through matrix exponentiation,
\begin{align}
U_i(\tau'')
&=
\exp\left[
-2\Delta\tau\,ig a_\perp
\frac{E^i(\tau')}{\tau'}
\right]U_i(\tau),
\\
U_\eta(\tau'')
&=
\exp\left[
-2\Delta\tau\,ig a_\eta
\tau' E^\eta(\tau')
\right]U_\eta(\tau),
\end{align}
where $\tau''=\tau+2\Delta\tau$. In all equations, the evolution is discretized in terms of the so-called
plaquette variables, defined as:
\begin{equation}
    U_{\mu\nu}(\mathbf{x})
    =
    U_\mu(\mathbf{x})
    U_\nu(\mathbf{x}+\hat{\mu})
    U_\mu^\dagger(\mathbf{x}+\hat{\nu})
    U_\nu^\dagger(\mathbf{x}),
    \label{eq:lattice_plaquette}
\end{equation}
where $\hat{\mu}$ denotes a displacement by one
lattice spacing along the $\mu$ direction.

\section{Heavy Quarks in glasma}
\label{sec:HQGlasma}

\subsection{Toy Model}
\label{subsec:toymodel}
We begin by considering 
a toy model of
a two-level quantum system
coupled to an external random
fluctuating electric field.
In order to be consistent with the notations used in the forthcoming sections, we call the two states \textit{singlet} and \textit{octet}, respectively.
The Hamiltonian of the two-level system is inspired from \cite{Brambilla:2016wgg}, which uses a non-relativistic form of the QCD Lagrangian. We begin with 
\begin{equation}
    H = E_S |S\rangle\langle S| + E_O |O\rangle\langle O|
+ g \bm r \cdot \bm E (|S\rangle\langle O| +  |O\rangle\langle S|),
\label{eq:eq_qm_3}
\end{equation}
where $\bm{E}\equiv\bm{E}(t)$ is the external electric field and $g$ is the strong coupling constant (we use $g=2$). $|S\rangle$, $|O\rangle$ are the singlet and the octet states, $E_S$ and $E_O$ are the energy eigenvalues in these states when $\bm E=0$,  $\bm{r}$ denotes the relative distance between the quark and antiquark. To study the evolution of the density matrix of the system, we rewrite the interaction term of the Hamiltonian in (\ref{eq:eq_qm_3}) in the interaction picture:
\begin{equation}
    H_I(t) = g \bm{r} \cdot \bm{E} \left( e^{i \omega t} |S\rangle \langle O| + e^{-i \omega t} |O\rangle \langle S| \right),
\label{eq:l1_1807}
\end{equation}
with $\omega = (E_S - E_O)$. $H_I(t)$ can be written as
\begin{equation}
H_I(t) = \Gamma(t)\sum_{\ell=1}^2s_\ell(t),
\label{eq:li_1810}
\end{equation}
where $s_\ell(t)$ and $\Gamma(t)$ denote the system and the environment operators respectively. In particular, from Eq.~\eqref{eq:l1_1807} we get,
\begin{equation}
s_1(t) = e^{i\omega t}\left(\begin{array}{cc}
  0   & 1 \\
  0   & 0
\end{array}\right),~~~s_2(t) = e^{-i\omega t}\left(\begin{array}{cc}
  0   & 0 \\
  1   & 0
\end{array}\right),
\label{eq:li_1812}
\end{equation}
\\
in the $S,O$ basis, and $\Gamma = g \bm{r} \cdot \bm{E}$.

The evolution of the density matrix of the system over time is described by the master equation. Under the Born approximation, the master equation reads \cite{carmichael2013statistical}
\begin{equation}
\dot{\rho}(t)
=
-
\int_{0}^{t} \! dt'\,\mathrm{Tr}_E \Bigl\{\bigl[H_I(t),
\bigl[H_I(t'),\,{\rho}(t')\,\rho_E\bigr]\bigr]\Bigr\},
\label{eq:li_1822}
\end{equation}
where $\mathrm{Tr}_E$ denotes the trace over the environment, and $\rho_E$
is the density operator of the environment. We assume $\rho_E$ to be time-independent which is in agreement with the Born approximation. The equation (\ref{eq:li_1822}) can be rewritten in terms of the external electric field correlators $\langle E_i(t) E_j(t')\rangle$. 
Since the density matrix of a two-level system is given by 
\begin{equation}
\rho = \begin{pmatrix}
\rho_{SS} & \rho_{SO} \\
\rho_{OS} & \rho_{OO}
\end{pmatrix},
\label{eq:li_1839}
\end{equation}
we arrive at a set of four equations:
\begin{eqnarray}
\frac{d\rho_{SS}}{dt} &=&
{2g^2 r_i r_j}\int_0^t dt'\langle E_i(t) E_j(t')\rangle \label{eqn:li_1848_1}\notag \\
&&\cos[\omega(t-t')] \left( \rho_{OO}(t') - \rho_{SS}(t') \right), \\ 
\frac{d\rho_{SO}}{dt} &=&{2g^2 r_i r_j}\int_0^t dt'
\langle E_i(t) E_j(t')\rangle \notag\\ 
&&e^{i \omega (t - t')} \left( e^{2 i \omega t' } \rho_{OS}(t') - \rho_{SO}(t') \right), \label{eqn:li_1848_2}\\
\frac{d\rho_{OS}}{dt} &=&{2g^2 r_i r_j}\int_0^t dt'
\langle E_i(t) E_j(t')\rangle \notag \\
&&e^{-i \omega (t + t') } \left( - e^{2 i \omega t'} \rho_{OS}(t') +  \rho_{SO}(t') \right), \label{eqn:li_1848_3}\\
\frac{d\rho_{OO}}{dt} &=&{2g^2 r_i r_j}\int_0^t dt' \label{eqn:li_1848_4}
\langle E_i(t) E_j(t')\rangle \notag\\ 
&&\cos[\omega(t-t')] \left( \rho_{SS}(t') - \rho_{OO}(t') \right).
\end{eqnarray}

From (\ref{eqn:li_1848_1}-\ref{eqn:li_1848_4}) we find that the evolution of the density matrix elements is driven by the random fluctuations of the electric field through the two-time correlators. It is to be noted that the dynamics of the off-diagonal components of the density matrix is decoupled from that of the diagonal ones. Furthermore, an additional ensemble average over the configurations of the external field is not required, as this average has already been performed by tracing over the environment, leading to the appearance of the averaged correlators in the equations. The evolution equations are also consistent with the conservation of the probability:
\begin{eqnarray}
    \rho_{OO} + \rho_{SS} &=& 1 \\
    \dot{\rho}_{OO} &=& -\dot{\rho}_{SS}
\end{eqnarray}

The equations (\ref{eqn:li_1848_1}) and (\ref{eqn:li_1848_4}) remain valid even when the singlet and octet potentials are included in the interaction Hamiltonian. The potentials introduce additional terms proportional to $E_iV_{S/O}$ in the commutator evaluated in (\ref{eq:li_1822}). However, these terms vanish upon taking the trace over the environment as $\langle E_i \rangle=0$. On the other hand, the off-diagonal components of the density matrix will have non-vanishing contributions from the potentials,  but these do not affect the evolution of the diagonal counterparts, since their dynamics is decoupled as stated before.

\subsection{The QCD Model}
The 
two-level system analyzed in the
previous subsection
can be improved 
by the introduction of the heavy quark-antiquark fields in the 
$SU(3)$ color-singlet and color-octet configurations,
\begin{equation}
\mathcal{S} = S\frac{\bm 1_c}{\sqrt{N_c}},~~~\mathcal{O} = \sqrt{2}O^a T^a.
\label{eq:singlet_and_octet}
\end{equation}
The interaction Lagrangian reads
\begin{align}
\mathcal{L}_\mathrm{int} = \int d^3x \Bigl[
\mathrm{Tr}\Bigl(g\mathcal{O}^\dagger \bm r \cdot \bm E \mathcal{S}
&+ g\mathcal{S}^\dagger \bm r \cdot \bm E \mathcal{O} \nonumber\\
&+ \frac{g}{2}\mathcal{O}^\dagger
\{\bm r \cdot \bm E, \mathcal{O}\}\Bigr)\Bigr],
\label{eq:inte_lagra_night_0029}
\end{align}
where $E_i = E_{ib}T_b$, ($i=x,y,\eta$) is the chromoelectric field (we shall simply call it electric field in the rest of the article). The properties of the SU(3) generators,
\begin{equation}
\mathrm{Tr}(T_a T_b) = \frac{\delta_{ab}}{2},~~~
\mathrm{Tr}(T_a T_b T_c) = \frac{1}{4}(d_{abc} + i f_{abc}),
\label{eq:relazioni_notevoli}
\end{equation}
where $d_{abc}$ and $f_{abc}$ are the symmetric and antisymmetric structure constants, allow us to express the interaction Hamiltonian $H$ in the form:
\begin{equation}
H = H^{1} + H^{2},
\label{eq:eq_mec_qua_0050}
\end{equation}
with
\begin{equation}
H^{1} = -\frac{1}{\sqrt{2N_c}} g E_{ia}r_i \left(
|S\rangle\langle O^a| +  |O^a\rangle\langle S|
\right),
\label{eq:O-S_qm}
\end{equation}
describing the singlet-octet transitions, and
\begin{equation}
 H^{2} = -\frac{1}{2} g E_{ib}r_i   d_{abc}  |O^a\rangle\langle O^c|,
\label{eq:O-O_qm}
\end{equation}
responsible for the reshuffling of the octet states. 

A procedure similar to what has been done in the subsection \ref{subsec:toymodel} can be implemented here. The key difference is that the density matrix is now
\begin{eqnarray}
\rho = \rho_{SS}|S\rangle \langle S|+\sum_{a=1}^8 \rho_{aa} |O^a\rangle\langle O^a|
\label{eq:int_pi_rho_99}
\end{eqnarray}
with $\sum_{a=1}^8\rho_{aa}=\rho_{OO}$. To obtain the final set of evolution equations, one has to evaluate the trace over all the octet configurations. After a careful evaluation, we get the following equations for $\rho_{SS}$ and $\rho_{OO}$: 
\mycomment{
(which are coupled to each other but decoupled from the other components of the density matrix)
}
\begin{eqnarray}
\frac{d\rho_{SS}}{dt} &=&
\frac{2g^2 r_i^2}{2N_c}
\int_0^t dt'\mathcal{C}_i(t,t')\cos[\omega(t-t')]\label{eq:total_acca_121_S2}\\
&&(\rho_{OO}(t') - d_A \rho_{SS}(t')), \notag\\
\frac{d\rho_{OO}}{dt} &=& \frac{2g^2 r_i^2}{2N_c}
\int_0^t dt'
 \mathcal{C}_i(t,t') \cos[\omega(t-t')]\label{eq:total_acca_121_nn_S2}\\
&& \left(d_A \rho_{SS}(t') - \rho_{OO}(t') \right) \notag
\end{eqnarray}
where $\mathcal{C}_i$ is a color-singlet function with dimensions of [Energy]$^4$ and is related to the chromoelectric field correlators as follows:
\begin{equation}
\langle E_{ia}(t)E_{jb}(t')\rangle = \delta^{ij}\delta^{ab}\mathcal{C}_i(t,t').
\label{eq:correlator_glasma_1616}
\end{equation}
In the above equations, $N_c=3$ is the number of colors and $d_A=N_c^2-1=8$.
If one rewrites $\rho_{SS}$ in terms of $\rho_{OO}$, equation (\ref{eq:total_acca_121_nn_S2}) becomes,
\begin{align}
    \frac{d\rho_{OO}}{dt} = &\frac{4\pi \alpha_s r_i^2}{N_c}
    \int_0^t dt' \mathcal{C}_i(t,t') \cos[\omega(t-t')] \notag\\
    &\left[d_A -(1+d_A) \rho_{OO}(t') \right].
    \label{eqn:rhoOO_evol_eqn}
\end{align}
Note that the relative separation of the quark-antiquark pair in this model is fixed throughout the evolution and determines the type of heavy quark (antiquark) in the system. Keeping $r$ fixed in this problem
is partly justified by previous calculations
based on relativistic kinetic theory~\cite{oliva2025melting}
in which it was shown that the average separation between the quark and the
antiquark in the pair is almost constant in the early stage of the evolution,
as a result of the balance between the tightening of the
pair due to the attractive interquark potential and the broadening
due to the interaction with the gluon fields.\\

Before presenting the results obtained with the full 
color-electric field correlator, it is instructive to
highlight the behavior of
$\rho_{OO}$ in the case of Markovian dynamics.
Assuming the medium is isotropic, we consider a Markovian (memoryless) correlator
\begin{equation}
\mathcal{C}_M(t,t') = \mathcal{C}_0\delta(t-t^\prime),
\label{eqn:MarkovianCorrelator}
\end{equation}
in Eq.~\eqref{eqn:rhoOO_evol_eqn}. 
In this case, the evolution equation
can be solved analytically, giving
\begin{equation}
\rho_{OO}(t)
=
\rho_\mathrm{eq}(1-e^{-\Gamma t})
+
\rho_0
e^{-\Gamma t},\label{eq:rhoOO_analytic}
\end{equation}
with $\rho_\mathrm{eq}=\frac{d_A}{1+d_A}$, $\rho_0 \equiv \rho_{OO}(t=0)$ and
\begin{equation}
\Gamma
=
(1 + d_A)
\frac{4\pi\alpha_s r_i^2 \mathcal{C}_0}{N_c}.
\label{eq:GammaDEfinition}
\end{equation}
From Eq.~(\ref{eq:rhoOO_analytic}), it immediately follows that
the system relaxes
towards a universal fixed point
independently of $\rho_0$. 
Indeed, in the asymptotic limit
$t\rightarrow\infty$, the exponential terms vanish and one finds
\begin{equation}
\lim_{t\rightarrow\infty}\rho_{OO}(t)
=
\rho_\mathrm{eq},
\end{equation}
which corresponds to the equilibration of the color degrees of freedom.
Using $d_A=8$, the fixed point corresponds to
\begin{equation}
\rho_{OO}=\frac{8}{9},
\qquad
\rho_{SS}=\frac{1}{9},
\end{equation}
corresponding to the expected color-equilibrated state.

Moreover, it is straightforward to show that, for any initial condition
$0\leq\rho_0\leq1$, the solution~\eqref{eq:rhoOO_analytic} satisfies
$0\leq\rho_{OO}(t)\leq1$ at all times. Since
$\rho_{\mathrm{eq}}$ also belongs to the interval $[0,1]$,
Eq.~\eqref{eq:rhoOO_analytic} is a convex combination of
$\rho_{\mathrm{eq}}$ and $\rho_0$ with non-negative coefficients whose
sum is equal to unity. Therefore, $\rho_{OO}(t)$ necessarily remains in
the interval $[0,1]$ for any $t\ge0$. Since
$\rho_{SS}(t)=1-\rho_{OO}(t)$, it immediately follows that
$0\leq\rho_{SS}(t)\leq1$ as well. Thus, in the Markovian limit,
Eq.~\eqref{eqn:rhoOO_evol_eqn} preserves the positivity of the reduced
density matrix. The role of non-Markovian effects associated with the
finite memory time of the medium will be discussed in the next section.

\section{Results}
\label{sec:Results}
In this section, we present our results for the evolution of the reduced
density matrix of a static heavy quark--antiquark pair embedded in the
evolving glasma. Throughout this work, we use the terms ``$b\bar{b}$ pair" to describe a color dipole composed of a bottom and an anti-bottom quark, and ``$c\bar{c}$ pair" for a color dipole composed of a charm and an anti-charm quark. In this work, the average spatial separation $r$ is 
taken to be $0.2$ fm for a $b\bar{b}$ pair and $0.4$ fm for a $c\bar{c}$ pair, following \cite{oliva2025melting}. Moreover, $\omega$ 
is a free parameter representing the energy difference between the color-octet and color-singlet
pairs. In the Coulombic approximation, the singlet–octet potential difference at a characteristic quarkonium separation is of the order of twice the binding energy. Motivated by this estimate, we choose ($\omega\simeq2E_{\mathrm{binding}}$).
In turn, the binding energy for the lowest energy bound states has been calculated using $E_\text{binding}=M(Q\bar Q)-2M(Q)$, where $Q\bar{Q}$ denotes the $J/\Psi$ or the $\Upsilon$ mesons in the charm and beauty case, respectively. Therefore we set $\omega=2.2$ GeV for a $b\bar{b}$ pair and $\omega=1.1$ GeV for a $c\bar{c}$ pair.

We first consider model correlators that capture the essential features
of the color-electric field correlations of the environment while allowing us to isolate the effects of the longitudinal expansion from those of the
system--environment coupling.
Finally, we discuss the results obtained using the glasma correlators
computed from classical-statistical simulations.

\subsection{Results with model correlators}

Firstly, we study the evolution of $\rho_{OO}$ by solving
Eq.~(\ref{eqn:rhoOO_evol_eqn}) using two model correlators,
\begin{align}
    \mathcal{C}_{\mathrm{static}}(t,t') &=
    \mathcal{E}_0
    \exp\!\left[-\frac{(t-t')^2}{\tau_{\mathrm{mem}}^2}\right], 
    \label{eq:corrstaticmemory}\\
    \mathcal{C}_{\mathrm{exp}}(t,t') &=
    \mathcal{E}_0
    \frac{\tau}{\sqrt{\tau^2+\left(\frac{t+t'}{2}\right)^2}}
    \exp\!\left[-\frac{(t-t')^2}{\tau_{\mathrm{mem}}^2}\right].
    \label{eq:corrdinamemory}
\end{align}
The first correlator (hereafter referred to as the static correlator) describes a static medium, while retaining the
finite temporal correlations characteristic of the glasma through the
memory time $\tau_{\mathrm{mem}}\sim 1/Q_s$, where $Q_s$ is the saturation momentum. For reference, $Q_s=2 \text{ GeV}$ would imply a memory time of $0.1 \text{ fm}$. The second correlator additionally incorporates the dilution of the energy density due to the
longitudinal expansion of the medium. The latter case provides a more
realistic description of the evolution of the glasma, since the equal-time
correlator decreases as
$\mathcal{C}_{\mathrm{exp}}(t,t)\propto 1/t$
for $t\gtsim\tau$. 
Here $\mathcal{E}_0=0.95~\mathrm{GeV}^4$ denotes the initial energy
density, while $\tau=0.01~\mathrm{fm}$ regulates the onset of the
longitudinal expansion: these parameter values are consistent with classical-statistical simulations of the glasma in pA collisions \cite{LAPPI200611,parisi2025anisotropic,parisi2026heavy}.\\
 
To begin with, we present our results for the evolution in 
a medium modeled by the static correlator.
Although the static correlator does not capture the full dynamics of the
glasma, it provides a useful reference case. By eliminating the effects
of the longitudinal expansion, it allows us to isolate the role played
by the finite memory time in the evolution of the heavy quark--antiquark
density matrix.

\begin{figure}[t!]
    \centering
    \includegraphics[width=1.0\linewidth]{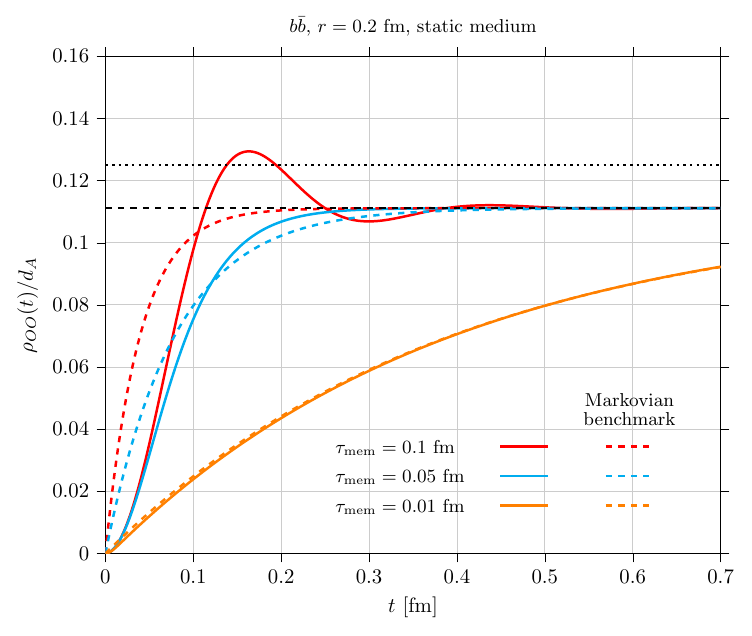}
    \caption{Impact of memory time $\tau_{\text{mem}}$ on the evolution of $\rho_{OO}$ of a $b\bar{b}$ pair in a static medium with the static correlator (\ref{eq:corrstaticmemory}) (solid) along with the corresponding Markovian benchmark (dashed). The black dashed line denotes the color equilibration value $\rho_{OO}=8/9$, while
    the dotted line corresponds to $\rho_{OO}=1$.}
    \label{fig:taumemeffect}
\end{figure}

In Fig.~\ref{fig:taumemeffect} 
we plot $\rho_{OO}/d_A$ of a $b\bar{b}$ pair versus time for the static
correlator~\eqref{eq:corrstaticmemory}, for several values of 
$\tau_\mathrm{mem}$. The initial condition is fixed as $\rho_{OO}(0)=0$. For comparison, we present the evolution obtained using both the static and the corresponding Markovian correlators. For each case, the strength of the Markovian correlator is chosen such that the total correlation strength is preserved relative to the static case. More specifically, the coefficient $\mathcal{C}_0$ in (\ref{eqn:MarkovianCorrelator}) is determined by requiring the static correlator to converge, in the distributional sense, to the corresponding Markovian correlator 
and is given by, 
\begin{equation}
    \mathcal{C}_0 = \mathcal{E}_0\tau_\text{mem}\sqrt{\pi}.
\end{equation}
This prescription allows for a consistent comparison between the finite-memory and Markovian descriptions.
These results are useful to investigate the role of memory 
in the correlations of the color-electric field on the 
transitions of the pairs from singlet to octet in the simplest
geometrical configuration possible. We note that the case with the smallest $\tau_\mathrm{mem}$ is in fair agreement with 
Eq.~\eqref{eq:rhoOO_analytic}: in other words, as the memory time is progressively reduced, the evolution obtained with the static correlator converges toward the corresponding Markovian result.
On the other hand, we notice that by increasing $\tau_\mathrm{mem}$, the singlet-to-octet transitions become faster and the system
reaches the color equilibration more quickly.
We also observe that, as the memory time of the medium is increased, the
evolution develops an overshooting before relaxing towards the
asymptotic equilibrium value. For sufficiently large memory times, the
overshooting even drives the singlet population temporarily below zero, or
equivalently the octet population above unity, thereby violating the
positivity of the reduced density matrix. Since the Markovian limit was
shown analytically to preserve positivity, this behavior should be
regarded as unphysical. A possible interpretation of this fact is that, as the $\tau_{\text{mem}}$ is increased, the
correlator becomes broader in time. \mycomment{
\textcolor{orange}{PBG: I feel this specific part : "and the environment retains memory of the system over increasingly longer time scales" would be better located after we speak of the backreaction of the quarkonia on the system \textcolor{purple}{--(Done!!)}}
} Once $\tau_\text{mem}$ becomes
comparable with the intrinsic evolution time of the heavy quark--antiquark
pair, the assumption that the environment evolves independently of the
system becomes progressively less justified. This, in turn, suggests
that the Born approximation underlying the derivation of the evolution
equation may no longer provide an accurate description. In particular,
the standard assumption that the total density matrix remains
approximately factorized as $
\rho_{\rm tot}(t)\simeq
\rho_{\rm sys}(t)\otimes\rho_{\rm env}(t)
$
may cease to be valid, since significant system--environment
correlations can build up during the evolution. In this regime, the
non-Markovian memory encoded in the correlator is likely to be
accompanied by an increasingly important backreaction of the system on
the environment, causing it to retain memory of
the system over increasingly longer time scales. This phenomenon is neglected in the present treatment.

\begin{figure}[t!]
    \centering
    \includegraphics[width=1.0\linewidth]{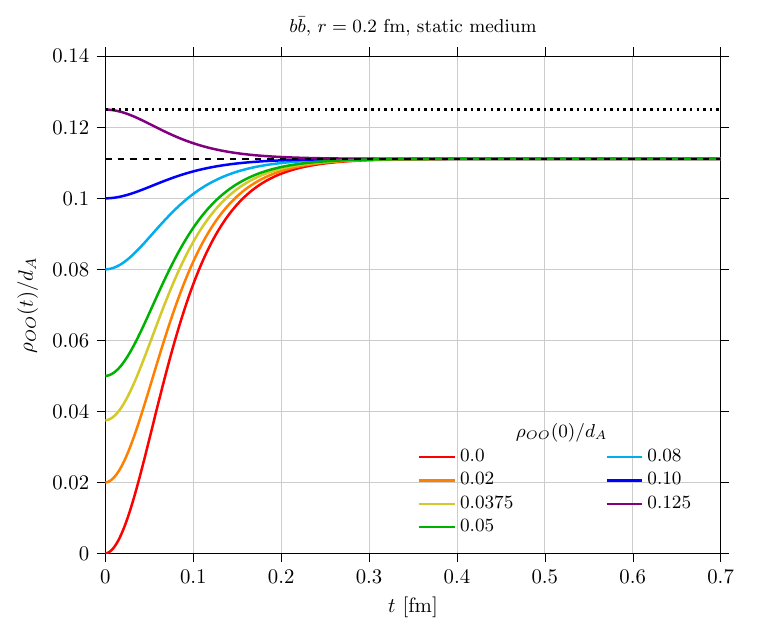}
    \includegraphics[width=1.0\linewidth]{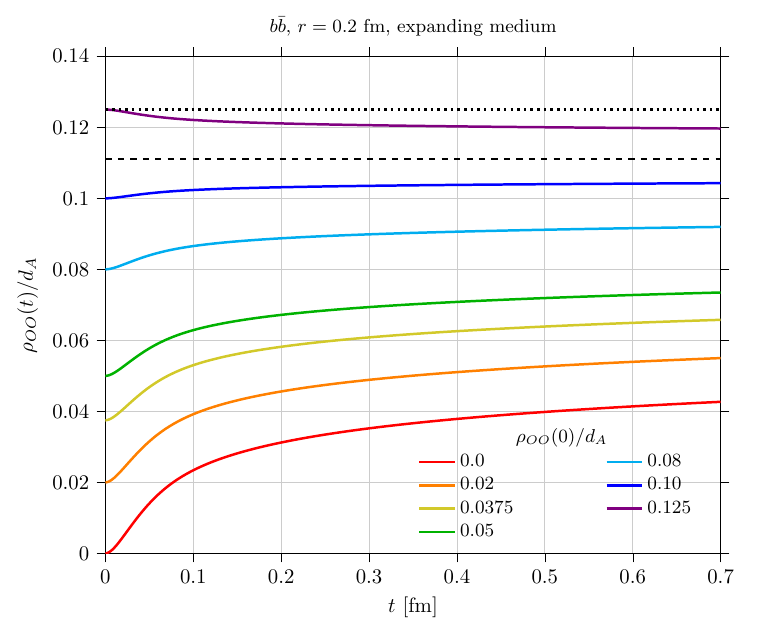}
        \caption{
        Evolution of $\rho_{\text{OO}}$ of a $b\bar{b}$ pair inside a medium which is static (top) and expanding (bottom) for 
        various initializations.
        Calculations are performed with $\tau_\mathrm{mem}=0.05$ fm
        and $\mathcal{E}_0=0.95$ GeV$^4$. The dashed line corresponds to the color-equilibration value 
        $\rho_{OO}=8/9$, while the dotted line denotes
        $\rho_{OO}=1$.} 
    \label{fig:rhoOO vs t analytical}
\end{figure}

In the upper panel of
Fig.~\ref{fig:rhoOO vs t analytical} 
we plot
$\rho_{OO}(t)$ for the case of a $b\bar{b}$ with the static correlator,
for different values of the initial color octet component.
We choose $\tau_\mathrm{mem} = 0.05$ fm, which is of the order of the inverse saturation scale $Q_s$: this value results in a transition rate $\Gamma\approx12.644 \text{ fm}^{-1}$, which corresponds to a relaxation time of about $0.079$ fm. The main purpose of the figure is to show how, even in the presence of correlations, $\rho_{OO}$ approaches the equilibrium value
regardless of the initial condition used. Indeed, we see that in all cases the system undergoes rapid singlet-to-octet transitions in this medium, reaching color equilibration at around $\tau\approx0.3$ fm. 

\mycomment{
\textcolor{orange}{PBG: the natural scale is not $\tau_{\text{mem}}$, but $1/\Gamma$.}
\textcolor{purple}{BM: We just wanted to say that for a time much larger than the memory time of the medium, the system converges to the color equilibration limit}
}

In the lower panel of Fig.~\ref{fig:rhoOO vs t analytical}, we show the
time evolution of $\rho_{OO}$ obtained using the expanding correlator
given in Eq.~\eqref{eq:corrdinamemory}. 
As the medium expands, the strength of the color-electric field
correlations decreases, and the gluonic environment progressively loses
its ability to induce singlet-to-octet transitions. Consequently,
$\rho_{OO}/d_A$ grows more slowly than in the static case and, in
general, does not reach the color-equilibrated value discussed above.
This demonstrates that the longitudinal expansion of the medium
has a
significant impact on the color dynamics of the heavy quark--antiquark
pair.
Another remarkable feature is that the asymptotic state depends
sensitively on the initial octet population. In other words, unlike in the
static case, the expanding medium does not drive the system towards a
universal fixed point, since the dilution of the color-electric fields
eventually freezes the color transitions before equilibration can be
achieved.

\subsection{Results with evolving glasma}

\begin{figure}[t!]
    \centering
    \includegraphics[width=1.00\linewidth]{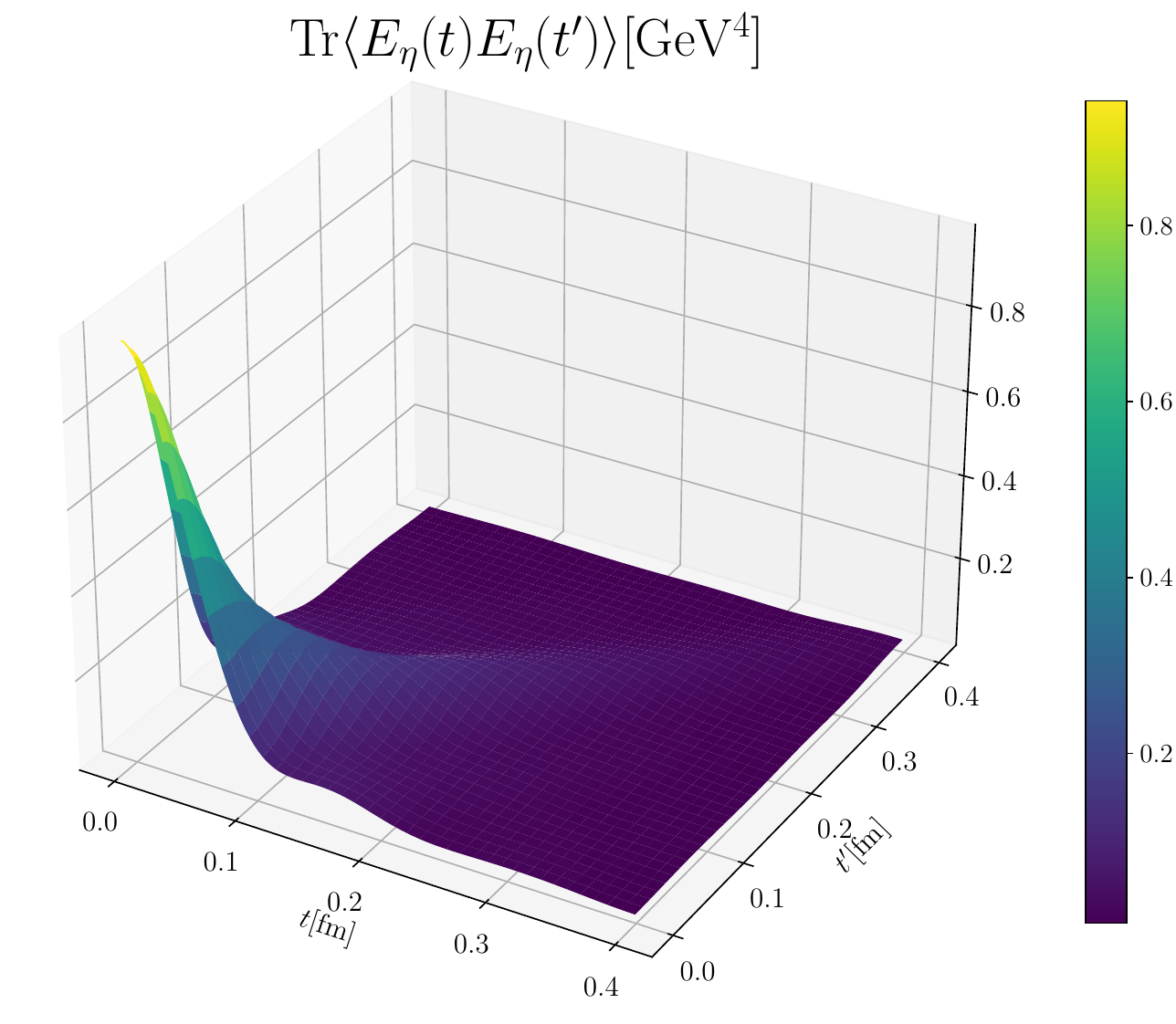}
    \includegraphics[width=1.00\linewidth]{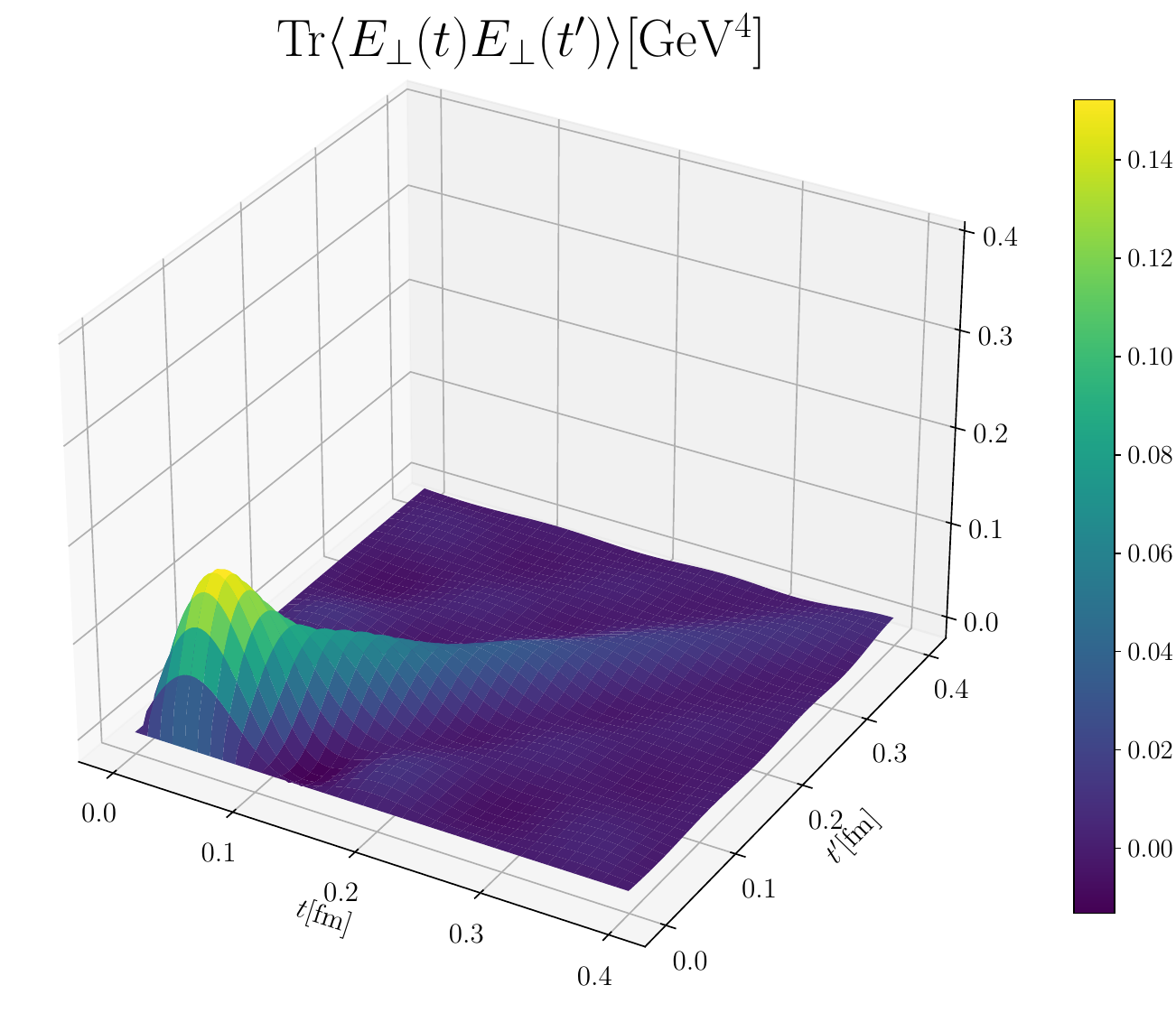}
    \caption{Two-time correlators of the color-electric fields, as obtained from the solution of the CYM equations in real-time for a pA collision averaged over 50 events. Upper and lower panels 
    respectively
    correspond to $\mathrm{Tr}\langle E_\eta(t)E_\eta(t^\prime)\rangle$ and $\mathrm{Tr}\langle E_\perp(t)E_\perp(t^\prime)\rangle$ as defined in (\ref{eq:TrEzEz}) and (\ref{eq:TrETET}).  
}
    \label{fig:correlators}
\end{figure}

Next, we turn to the evolution of $\rho_{OO}$ for a heavy
quark--antiquark pair embedded in a realistic evolving glasma. 
The key
input from the glasma simulations is provided by the two-time
color-electric field correlators $\langle E_i(t)E_i(t') \rangle$ where $i=x,y,\eta$. 
Owing to the strong anisotropy of the
glasma at early times, the longitudinal and transverse color-electric
fields exhibit different correlation functions. However, the rotational
symmetry in the transverse plane is preserved, implying
\begin{equation}
\mathcal{C}_x=\mathcal{C}_y\equiv\mathcal{C}_T.
\end{equation}
Therefore, only two independent correlators are required to describe
the fluctuations of the color-electric fields, namely the transverse
correlator\footnote{\small Technically, $\mathcal{C}_\eta$ and $\mathcal{C}_T$ are functions of the two-time correlators and are defined later in (\ref{eq:RelCzEzEz}) and (\ref{eq:RelCzETET}). We refer to them simply as correlators for the sake of brevity.} $\mathcal{C}_T$ and the longitudinal correlator
$\mathcal{C}_\eta$.

In Fig.~\ref{fig:correlators} we plot the
correlators obtained from the solution of the Classical Yang-Mills (CYM) equations,
for an initialization approximately 
corresponding to a high multiplicity proton-nucleus (pA) collision. 
The correlators have been computed on a 64 $\times$ 64 square grid of 
transverse size $L=3$ fm. 
They agree with those computed in \cite{parisi2025anisotropic} 
for the calculation of the
diffusion coefficient of heavy quarks in the early stage of pA collisions.
Although the pre-equilibrium stage is relevant up to $\sim 0.3-0.4$ fm
in high-energy nuclear collisions, the simulations have been performed up to 0.7 fm for the sake
of illustration. Ensemble average has been obtained with 50 events. 
We have checked that this numerical setup is 
robust enough to minimise statistical errors 
and ensure numerical convergence, while optimizing computational time.

In more detail, in the upper panel of Fig.~\ref{fig:correlators}
we plot the quantity
\begin{equation}
\mathrm{Tr}\langle E_\eta(t) E_\eta(t^\prime)\rangle
=
 \frac{1}{2} \sum_{a=1}^{d_A} \langle 
E_\eta^a(t) E_\eta^a(t^\prime) 
 \rangle,
\label{eq:TrEzEz}
\end{equation}
where we used $\mathrm{Tr}(T_a T_b) = \delta_{ab}/2$.
From this and Eq.~\eqref{eq:correlator_glasma_1616} we obtain
\begin{equation}
\mathcal{C}_\eta(t,t^\prime) = \frac{1}{4}
\mathrm{Tr}\langle E_\eta(t) E_\eta(t^\prime)\rangle.
\label{eq:RelCzEzEz}
\end{equation}
The finite
width of the ridge around the diagonal $t=t'$ reveals that the medium
possesses a finite memory time of the order of $Q_s^{-1}$,
rather than behaving as a Markovian
environment. At the same time, the overall amplitude of the correlator
is strongly peaked at early times and decreases rapidly during the
evolution, reflecting the rapid dilution of the glasma fields caused by
the longitudinal expansion.

In the lower panel of Fig.~\ref{fig:correlators}, we plot
\begin{equation}
\mathrm{Tr}\langle E_\perp(t)E_\perp(t^\prime)\rangle \equiv
\frac{1}{2}
\mathrm{Tr}\langle E_x(t) E_x(t^\prime) 
+
E_y(t) E_y(t^\prime)\rangle,
\label{eq:TrETET}
\end{equation}
from which we obtain
\begin{equation}
\mathcal{C}_T(t,t^\prime) = 
\frac{1}{4}
\mathrm{Tr}\langle E_\perp(t)E_\perp(t^\prime)\rangle.
\label{eq:RelCzETET}
\end{equation}
similarly to Eq.~\eqref{eq:RelCzEzEz}.
In contrast to the
longitudinal component, the correlator is strongly suppressed at the
earliest times, reflecting the fact that the transverse color-electric
fields vanish in the initial glasma configuration. As the system
evolves, transverse fields are generated by the Yang--Mills dynamics,
and the correlator rapidly acquires a finite extent away from the line
$t=t'$. This demonstrates that the transverse color-electric fields also
retain memory of their past evolution over a finite time interval.
At later times, both the correlation time and the overall structure of
the transverse correlator become comparable to those of the longitudinal
component, while its magnitude gradually decreases as a consequence of
the longitudinal expansion of the glasma.

\begin{figure}[t!]
    \centering
    \includegraphics[width=1.0\linewidth]{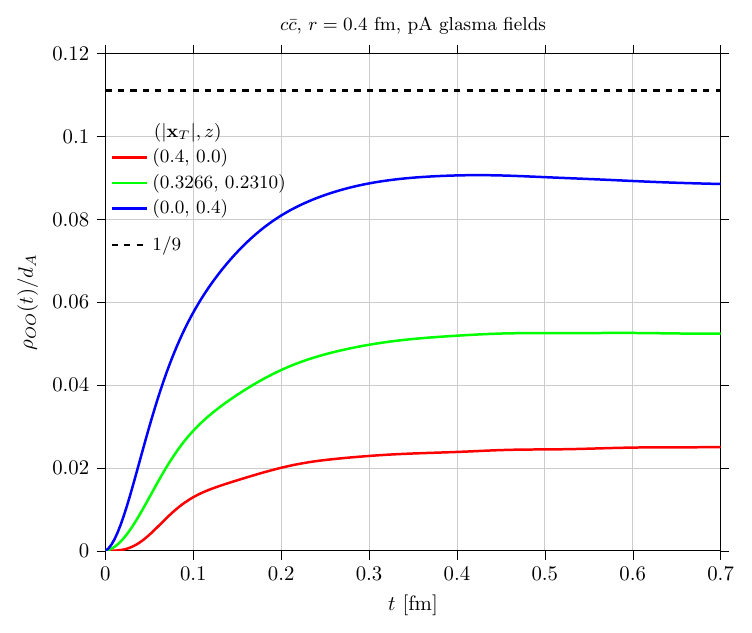}
    \includegraphics[width=1.0\linewidth]{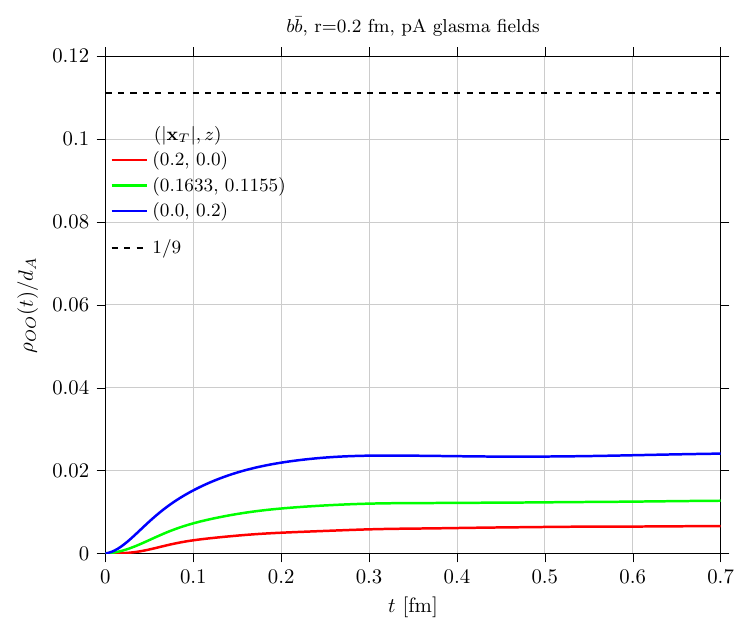}
    \caption{Evolution of $\rho_{OO}/d_A$ of $c \bar c$ (upper panel) and 
    $b \bar b$ (lower panel) pairs 
    in an evolving glasma produced in pA collisions. 
    Several orientations ($\mathbf{x}_T,z$) of the color dipole have been investigated. $|\mathbf{x}_T|,z$ are measured in fm. The dashed line indicates the color equilibration limit 1/9.
    }
    \label{fig:rho_OO vs t pA}
\end{figure}

Equipped with the color-electric correlators 
we compute the evolution of $\rho_{OO}$ by virtue of
Eq.~\eqref{eqn:rhoOO_evol_eqn}. 
Since the field correlators are anisotropic, the evolution of 
$\rho_{OO}$ depends on the orientation of the color dipole moment.
The results are shown in Fig. \ref{fig:rho_OO vs t pA}, where we show 
$\rho_{OO}/d_A$ vs proper time $t$ for several orientations of the quark-antiquark dipole set by the vector $\mathbf{x}_T$ (composed of transverse coordinates $x,y$) and the longitudinal coordinate $z$. For simplicity, we will use the vector notation $\bm{r}=(\mathbf{x}_T,z)$.

We begin by discussing the upper panel of
Fig.~\ref{fig:rho_OO vs t pA}, where we show the time evolution of
$\rho_{OO}/d_A$ for a $c$$\bar c$ pair initially prepared in a color-singlet
state. The different curves correspond to different orientations of the
color-electric dipole with respect to the collision axis. The red curve
represents a dipole lying entirely in the transverse plane, while the blue
curve corresponds to a dipole aligned along the longitudinal direction. The
green curve represents an isotropically oriented dipole, with
$x^2=y^2=z^2=r^2/3$.
As expected, 
the largest singlet-to-octet transition rate
is obtained
when the dipole is aligned along the longitudinal direction. 
In this
configuration, the transition is driven predominantly by the longitudinal
chromoelectric field correlator, whose fluctuations are stronger during the
early stages of the glasma evolution. 
By contrast, when the dipole lies in the
transverse plane, the transition is controlled by the transverse correlator,
whose fluctuations are weaker because of the intrinsic anisotropy of the
initial glasma fields. Consequently, the singlet-to-octet transition is less
efficient in this configuration. As expected, the isotropically oriented
dipole exhibits an intermediate behavior between the two limiting cases. We notice that in all cases, the octet population never
reaches the color-equilibrium value 
shown by the
horizontal dashed line. Consequently, we also find that the positivity violation observed in Fig. \ref{fig:taumemeffect} for the static correlator (\ref{eq:corrstaticmemory}) is not observed for the glasma correlator.
This reflects the rapid dilution of the
chromoelectric field correlators as a result of the expansion,
which reduces the strength of the stochastic color fields that
drive the singlet-to-octet transitions. 
As a result, the transition rates become
progressively smaller, and the color composition of the $c$$\bar c$ pair
effectively freezes before color 
equilibrium is attained.

The lower panel of Fig.~\ref{fig:rho_OO vs t pA} shows the corresponding
results for a $b$$\bar b$ pair. Qualitatively, the evolution closely follows
that observed for the $c$$\bar c$ pair. 
In particular, the dependence on the
dipole orientation remains unchanged: 
the largest singlet-to-octet conversion
is obtained for a dipole aligned along the longitudinal direction, 
while the
smallest transition rate 
is found for 
a dipole lying in the transverse
plane.
It is also worth noting that we typically have $\tau_{\rm mem}\cdot\omega \ltsim 2\pi$, indicating that the characteristic autocorrelation time of the medium is shorter than, or at most comparable to, the intrinsic oscillation timescale of the quarkonium.


Quantitatively, however, the octet population is 
significantly reduced with
respect to the $c$$\bar c$ case. 
This is a direct consequence of the smaller
size of the $b$$\bar b$ dipole, whose radius is 
approximately one half that of
the $c$$\bar c$ pair. Since the interaction with the chromoelectric 
field is
mediated by the color-electric dipole moment, 
whose strength is proportional to
the dipole size, the coupling to the bulk fields is 
correspondingly reduced.
As a consequence, the singlet-to-octet transition rate 
is suppressed by a factor of 4.

\begin{figure}[h]
    \centering
    \includegraphics[width=1.0\linewidth]{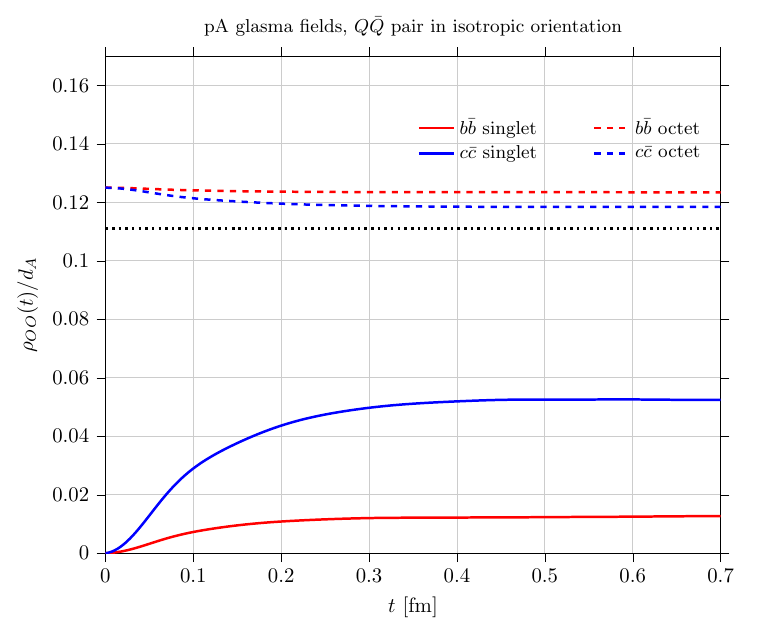}
    \caption{Evolution of $\rho_{OO}/d_A$ of a  $Q\bar{Q}$ pair ($b\bar{b}$ in red and $c\bar{c}$ in blue) in glasma produced in pA collisions,
    up to $t=0.7$ fm from different initial color states. The color dipole is in isotropic orientation in both the cases ($\langle x^2\rangle = \langle y^2\rangle = \langle z^2\rangle = 
\langle  r^2\rangle/3$). The black dotted line indicates the color equilibration limit 1/9.}
    \label{fig:rho_OO vs t pA diff init}
\end{figure}


We plot in Fig.~\ref{fig:rho_OO vs t pA diff init}
the evolution of $\rho_{OO}$ for a given (isotropic) orientation but with different initial conditions.
The solid curve represents the $Q\bar{Q}$ pair initialized in a color singlet state and the dashed curve represents the initialization of the system in a color octet state. We find that the evolution of system relies heavily on the initial conditions. This is a consequence of the term $(d_A -(1+d_A) \rho_{OO}(t))\equiv\Delta$ in the evolution equation, which 
governs the rate of change of $\rho_{OO}$ (see (\ref{eqn:rhoOO_evol_eqn})). As the initial $\rho_{OO}$ is increased, $\Delta$ gets smaller resulting in smaller rate of change of $\rho_{OO}$. In other words, one cannot expect more singlet-octet transitions to occur in a system which is already initialized very close to a full octet state.
\mycomment{In this case, we also initialize the system in a mixture of
singlet and octet state, assuming $\rho_{OO} \neq 0$ at
$\tau=0$. This is done in order to estimate the effect
of an octet component in the initial state on the 
dissociation probability at later times. The red and purple curves represent the extreme cases corresponding to 100\% and 0\% singlet initializations respectively.}

\begin{figure}[h]
    \centering
    \includegraphics[width=1.0\linewidth]{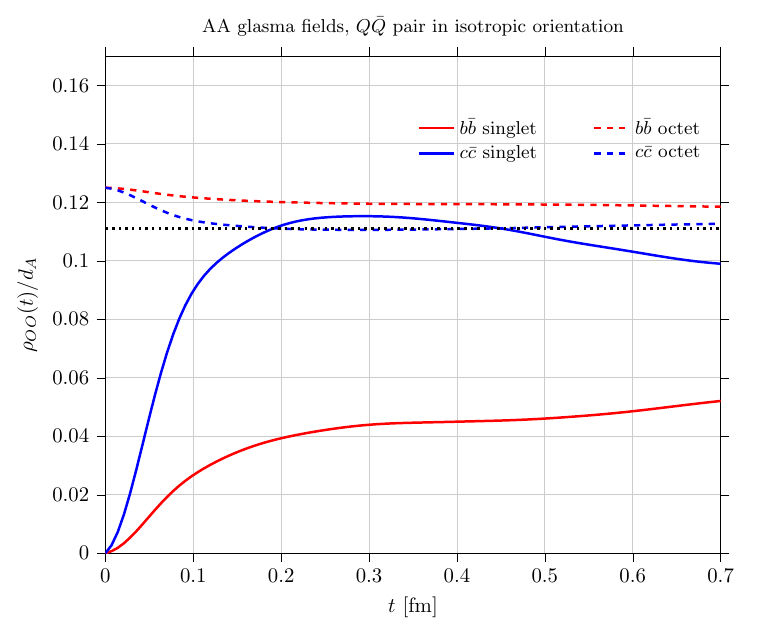}
    \caption{Evolution of $\rho_{OO}/d_A$ of a  $Q\bar{Q}$ pair in glasma produced in an AA collision, up to $t=0.7$ fm from different initializations for a  $Q\bar{Q}$ pair ($b\bar{b}$ in red and $c\bar{c}$ in blue) in an isotropic orientation ($\langle x^2\rangle = \langle y^2\rangle = \langle z^2\rangle = 
\langle r^2\rangle/3$). The black dotted line corresponds to the color equilibration value 1/9.}
    \label{fig:rho_OO vs t AA}  
\end{figure}

The qualitative picture remains the same for the case of AA collisions, see Fig.\:\ref{fig:rho_OO vs t AA}. Also here, the decreasing electric fields of the environment stop driving the transitions eventually, resulting in a freeze-out. However, the intensity of the chromoelectric fields in AA collisions is larger than that in pA collisions, causing the singlet-octet transitions to be much stronger. Here we now observe the $\rho_{OO}$ of $c\bar{c}$ pair fluctuating around the color equilibration limit, as the dynamics is also enhanced by the quark-antiquark separation in $c\bar{c}$ pair, which is twice that of $b\bar{b}$. One also finds the system to be almost fully color equilibrated when initialized in an octet configuration.

\mycomment{COMMENT BY BINU: I believe the crossing above 1/9 with AA glasma correlators when $r=0.4$ fm is because of the fact that the correlators are stronger for AA collisions plus doubling the dipole size greatly enhanced the dynamics of the system. For your reference, I'm also attaching the evolution plots with pA glasma correlators for $r=0.2$ fm and $r=0.4$ fm.
}

\subsection{Comparison with classical statistical simulations}

Previously, heavy quark dynamics in the early stages of a collision has been studied in a semiclassical approach \cite{oliva2025melting,pooja2024cc}, where the time evolution of the coordinate, the momentum and the color charge of the quarks are described by the so-called Wong equations \cite{wong1970field}. The comparison with the semiclassical Wong approach is motivated by the fact that both formalisms address the same physical problem, namely the color evolution of a $Q\bar{Q}$ pair propagating through the early glasma. 
In particular, in~\cite{oliva2025melting} the authors
investigated the singlet-to-octet conversion within a classical transport description based on the Wong equations. In the laboratory frame, such evolution equations are given by
\begin{align}
    \frac{dx^i}{dt} &= \frac{p^i}{E}, \\
    \frac{dp^i}{dt} &= gQ^a F^{i\mu,a} \frac{p_\mu}{E} - \frac{\partial V}{\partial x^i}, \\
    \frac{dQ^a}{dt} &= -gf^{abc}A_\mu^b Q_c \frac{p^\mu}{E},
\end{align}
where the index $i=x,y,z$, $\mu=0,1,2,3$ and $E=\sqrt{\bm p^2+M^2}$ is the kinetic energy of the heavy quark with mass $M$. All that said, it is therefore natural to compare the singlet survival probability obtained in the present open-quantum-systems framework with the corresponding semiclassical result in the existing literature \cite{oliva2025melting}.\\

\begin{figure}[t!]
    \centering
    \includegraphics[width=1.0\linewidth]{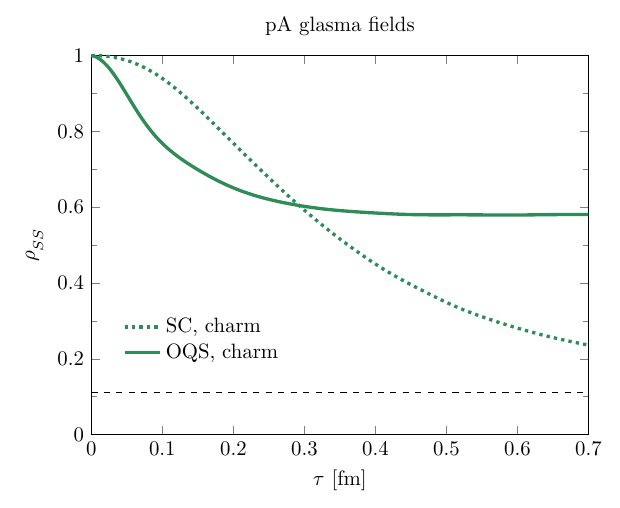}
    \caption{Comparison of $\rho_{SS}$ of a $c\bar{c}$ pair in glasma produced in pA collisions. Solid line represents the result of the current article and dotted line represents the semiclassical result obtained in \cite{oliva2025melting}. The dashed black line represents the color equilibration limit.}
    \label{fig:OQSvsSC}
\end{figure}

\mycomment{
\begin{figure}[h]
    \centering
    \includegraphics[width=1.0\linewidth]{images/AA_rhoOO_all_orientations_cropped.png}
    \caption{Evolution of $\rho_{OO}/d_A$ up to $t=0.7$ fm for AA collisions for different orientations of the color dipole.}
    \label{fig:rho_OO vs t AA all orient}
\end{figure}   

} 


Fig. \ref{fig:OQSvsSC} shows the values of $\rho_{SS}$ of a $c\bar{c}$ pair computed using the open quantum systems approach and the semiclassical approach. We observe that the values of $\rho_{SS}$ in the current work are in the same ballpark as in the semiclassical work up to $\tau\sim 0.3$ fm. In this regime, the relative separation $r$ is considered to be constant ($\approx 0.4$ fm) which is also shown in Fig. 3 of \cite{oliva2025melting}. The differences beyond $\tau=0.3$ fm can be understood by the fact that the spatial separation of the $c\bar{c}$ pair increases with time in the semiclassical approach, while it remains fixed throughout the evolution in our formalism. In particular, we observe that the $\rho_{SS}$ from the semiclassical simulation slowly approaches the color-equilibration limit $\rho_{SS}=1/9$, whereas the present OQS calculation does not. We have already seen the impact of relative separation on the dynamics of the heavy quarks in this work, but we believe that the varying distance between the heavy quarks in the pair at late times ($\tau>0.3$ fm) contributes additionally to the color dissociation of the heavy quarks. One can only confirm this hypothesis by implementing dynamical quarks in the open quantum systems formalism. We reserve this work for future studies.

The comparison should be understood with some care, since the two
descriptions do not contain the same microscopic dynamics. In the
present open-quantum-system framework, the evolution equation is
essentially a kinetic equation for the color degrees of freedom: the
coordinates and momenta of the  $Q\bar{Q}$ pair are not
dynamical variables, but enter only through effective parameters such
as the dipole size and the chromoelectric field correlators. Singlet-octet conversion is therefore described as a dipole-induced transition
driven by the fluctuating chromoelectric fields. By contrast, in the semiclassical Wong approach the position, momentum
and color charges of the quark and antiquark evolve simultaneously. The
octet component is generated by the relative dephasing of the color
precession of the two constituents in the local gauge field, rather than
by a transition between quantum color sectors. Therefore, while the two
approaches may lead to a similar early-time quadratic growth of the
octet population, there is no reason to expect quantitative agreement at
late times. The different late-time behavior should be regarded as a
natural consequence of the different dynamical content of the two
formalisms, rather than as an inconsistency between them.

Another important difference is that, in the semiclassical Wong description, the initial rate of color evolution is proportional to the squared transverse velocity when the heavy quarks are produced at mid-rapidity (as in \cite{oliva2025melting})
of the heavy quarks, whereas in the present OQS formulation the dynamics is instead controlled by the chromoelectric dipole interaction with the medium and does not consider the velocity of quarks, as the system is already static.

\mycomment{
does not contain this kinematic suppression.
}

\mycomment{
QUESTI CAPOVERSI DI CONFRONTO POI LI SISTEMO MEGLIO
}

\section{Conclusions and Outlook}
\label{sec:Conclusions}
We studied the color evolution of a 
static heavy quark-antiquark pair embedded in an evolving 
glasma, using an approach that follows closely that of 
open quantum systems, where the quark-antiquark pair acts as the system 
and the \mycomment{bulk}evolving glasma acts as the environment. 
In this exploratory study, we implemented
a simplified 
model that encodes the interaction of the pair with the gluon fields of the medium
via a non-relativistic
color-dipole term, in which the size of the dipole, $r$, is kept fixed during the evolution. Within our model, the color-singlet and color-octet
components of the density operator are coupled to the fluctuations
of the gluon fields in the environment.
Consequently, this coupling triggers singlet-to-octet
as well as octet-to-singlet transitions. 
Therefore, this model is capable of capturing the melting of color-singlet, namely hadronic, states in the
early stages of the collisions, and of quantifying color evaporation,
that is, to estimate the amount of pairs initially in the octet state
that are converted into singlets due to the interactions with the gluon field. In our formalism, we related the
transition probabilities to the two-time correlators of the
color-electric fields of the evolving glasma. 
Therefore, the kinetics of the transitions is directly related to the
amplitude of the fluctuations  of the color-electric fields, and to the
width of their correlations in time.

We implemented two different sets of initializations for the
glasma, that roughly correspond to the central region of AA collisions 
and pA collisions.
Our calculations predicted that for AA collisions, 
within the short lifetime of the early stage, the
melting of charmed states takes place efficiently, as within $\tau\sim 0.2$ fm,
$\rho_{OO}$ reaches $\sim 0.9$ (or equivalently $\rho_{SS}$ reaches $\sim 0.1$) starting from a pure-singlet condition.
On the other hand,
for bottomomium-like states, this process is slower due to the
smaller size of the pair, and results in a less efficient 
conversion from singlet to octet states (see Fig.~\ref{fig:rho_OO vs t AA}).
For pA collisions, the dynamics is slower, due to the smaller intensity of the gluon fields. For example, after $\tau\sim 0.3$ fm we found that 90\% of $b\bar{b}$ pairs survive when initialized in a pure singlet configuration,
while for $c\bar{c}$ pairs at the same value of $\tau$ only about $60\%$ survives
(see Fig.~\ref{fig:rho_OO vs t pA diff init}).
\mycomment{
For example, after $\tau\sim 0.3$ fm we found that
the survival probability of $b\bar{b}$ pairs is $\sim 90\%$ of the initial ones,
while for $c\bar{c}$ pairs at the same value of $\tau$ is $\sim 60\%$
}

We then compared the results of this study for pA collisions 
to previous calculations
done in a semiclassical approach.
We found that for the very early times,
namely up to $\tau\sim 0.3$ fm,
our results are in the same ballpark
as those of \cite{oliva2025melting}.
The present results then deviate from the semiclassical calculations
of~\cite{oliva2025melting}, at late times. In particular, our results show a saturation of
the color-singlet (and color-octet) survival probabilities,
due to the lowering of the magnitude of the correlator of the color-electric fields;
on the other hand, in~\cite{oliva2025melting} the probabilities
continue to evolve up to color equilibration.
This difference in behavior is most likely due to the fact that in the semiclassical work, the pairs can effectively melt down into their constituents, which then can diffuse independently in the bulk fields increasing their separation and de-correlating their colors.

Despite the simplicity of the approach presented here,
our work paves the way for more realistic calculations in which
one includes the dependence of the density operator elements
also on the coordinates, which we plan to add in a future work.
This would allow us to study in detail the singlet-to-octet
as well as the octet-to-singlet transitions in the early
stages of high-energy nuclear collisions and to compare 
our predictions more quantitatively with the existing semiclassical calculations. We believe that the final states of the heavy quarks obtained after the evolution within the glasma phase may serve as the initial condition for their subsequent evolution in the QGP phase.

\mycomment{
----------------------------------

--COMMENTS (30 JUNE 2026)--

\begin{itemize}
    \item Early time:
classical - small velocity of Q and Qbar - slower dynamics

Quantum - static, but dipole moment - medium interaction rotates the color and then dilution of medium slows it down

\item ccbar results - same ballpark

bbbar results - some difference, could be due to multiple factors (color rotation, increasing sep, mass)

\item First work - exploratory work - not full analysis - open door to more qualitative analysis

Running of more statistical simulations mimicking quantum calculations

----------------------------------
\end{itemize}
}

\subsection*{Acknowledgments}
M.~R. acknowledges G. Chiatto and G. Coci for discussions.
G.P. is supported by the Research Council of Finland, the Centre of Excellence in Quark Matter and by the European Research Council (ERC, grant agreement No. ERC-2023-101123801 GlueSatLight). The content of this article does not reflect the official opinion of the European Union and responsibility for the information and views expressed therein lies entirely with the authors.

\subsection*{Data availability}
The data that support the findings of this article are openly available in \cite{data_folder}.
\\

\mycomment{
\appendix

\section{Early time evolution of $\rho_{OO}$}\label{sec:appCommento}

At small times,  Eq.~\eqref{eqn:rhoOO_evol_eqn} gives
\begin{equation}
    \frac{d\rho_{OO}}{dt} = K t,
    \label{eq:Kt}
\end{equation}
where
\begin{equation}
K=
\frac{4\pi\alpha_s r^2}{N_c}
\mathcal{C}(0,0)
\left[
d_A-(1+d_A)\rho_{OO}(0)
\right].
\end{equation}
The quadratic increase at early times is a generic feature of the
master equation approach. In this framework, singlet-octet transitions
are induced by the chromoelectric dipole interaction between the
quark-antiquark pair and the fluctuating gluon fields of the medium.
Therefore, the microscopic mechanism responsible for the initial color
evolution differs from that emerging from the Wong equations, where
the dynamics is instead driven by the relative color precession of the
quark and antiquark.

We can compare this early-time evolution with that obtained
from the Wong equations.
\mycomment{PROF: QUI METTO LA SOLUZIONE GENERALE CHE HO TROVATO
SULLE ALTRE NOTE}
For a pure singlet initialization,
we get from the Wong equations
\begin{equation}
P_O(\tau)
=
\frac{1}{6}
\left\langle
\left(\Omega_A^b-\Omega_B^b\right)^2
\right\rangle_{\tau_0}
(\tau-\tau_0)^2,\label{eq:PO_lll_singlet}
\end{equation}
with
\begin{equation}
\left\langle
(
\Omega_A^b-\Omega_B^b)^2
\right\rangle_{\tau_0}
=
2\pi\alpha_s
\left\langle
\frac{p_T^2}{E^2}
\right\rangle
\left\langle
(A_i^b(x_A)
+A_i^b(x_B))^2
\right\rangle_{\tau_0}.
\label{eq:PO_lll_2_domega_3}
\end{equation}
Here $E=\sqrt{p_T^2+m^2}$ denotes the initial kinetic energy
of the quark and the antiquark in the pair, and $\tau_0$ is the formation time.

From Eqs.~\eqref{eq:PO_lll_singlet} and~\eqref{eq:PO_lll_2_domega_3}
we see that the initial growth of the octet population
is controlled by the average squared transverse velocity of the heavy quarks
and by the fluctuations of the gauge potentials at $\tau=\tau_0$.
The quantities $\Omega_A^b$ and $\Omega_B^b$ represent the local angular
frequencies governing the color precession of the quark and the antiquark
in color space. Whenever the two constituents experience different color
precession rates, their color orientations gradually lose phase coherence.
The resulting dephasing drives the quark-antiquark pair away from the
\mycomment{pure}singlet configuration, leading to the population of the color-octet state.

It is worth emphasizing that the two approaches rely on rather different
microscopic pictures of the color dynamics. In the master equation
framework, the singlet and octet sectors are treated as distinct quantum
states, and the interaction of the chromoelectric dipole with the
fluctuating gluon fields induces genuine transitions between them.
Instead, in the Wong description the color charges evolve continuously
according to the classical equations of motion, and no discrete jump
between color representations takes place. The color orientation of the
quark and antiquark simply precesses in the local gauge field, with the
corresponding precession frequencies determined by the quantities
$\Omega_A^b$ and $\Omega_B^b$. The emergence of an octet component is
therefore not interpreted as a transition triggered by the interaction
with the medium, but rather as the consequence of the progressive loss
of phase coherence between the color rotations of the two constituents.
In this sense, the color-octet population arises as a manifestation of
color dephasing rather than the dipole-induced color transitions.

Therefore, it is not surprising that the two approaches do not lead to identical predictions for the early-time color dynamics. Although they capture the same qualitative phenomenon, namely the initial departure from the \mycomment{pure} singlet configuration, they are based on different microscopic mechanisms and on different dynamical degrees of freedom. Consequently, quantitative differences between their predictions should be regarded as a natural consequence of the distinct physical pictures underlying the two formalisms, rather than as an inconsistency between them.

The different microscopic pictures also provide a natural explanation
for the different late-time behavior obtained in the two approaches.
Indeed, the master equation employed in the present work is essentially
a kinetic equation for the color degrees of freedom only. The spatial
coordinates and momenta of the heavy quark-antiquark pair are not
dynamical variables, but rather enter through effective parameters,
such as the dipole size and the chromoelectric field correlators.
Consequently, the evolution describes the redistribution of the color
population while neglecting the feedback between color dynamics and the
orbital motion of the pair.

By contrast, the Wong equations describe the coupled evolution of the
position, momentum, and color charges of the quark and antiquark.
The color precession continuously modifies the Lorentz force acting on
the particles, while the trajectories determine the gauge fields sampled
by the pair, leading to a nontrivial interplay between orbital and color
dynamics. Therefore, it is not unexpected that the two formalisms,
although predicting the same qualitative short-time behavior, lead to
different late-time evolutions. Such differences should be viewed as a
direct consequence of the different dynamical content of the two
descriptions, rather than as an inconsistency between them.
}

\bibliography{biblio.bib}

@article{Mueller1990,
    author  = {Mueller, Alfred H.},
    title   = {Small-x Behavior and Parton Saturation: A QCD Model},
    journal = {Nucl. Phys. B},
    volume  = {335},
    pages   = {115--137},
    year    = {1990},
    doi     = {10.1016/0550-3213(90)90173-B}
}

@article{heinz2000evidence,
  title={Evidence for a new state of matter: An assessment of the results from the CERN lead beam programme},
  author={Heinz, Ulrich and Jacob, Maurice},
  journal={arXiv preprint nucl-th/0002042},
  year={2000}
}

@article{dusling2016novel,
  title={Novel collective phenomena in high-energy proton--proton and proton--nucleus collisions},
  author={Dusling, Kevin and Li, Wei and Schenke, Bj{\"o}rn},
  journal={International Journal of Modern Physics E},
  volume={25},
  number={01},
  pages={1630002},
  year={2016},
  publisher={World Scientific}
}

@article{Parisi:2026uhh,
    author = "Parisi, Gabriele and Murgana, Fabrizio and Greco, Vincenzo and Ruggieri, Marco",
    title = "{Elliptic flow of charm quarks produced in the early stage of pA collisions}",
    eprint = "2601.11123",
    archivePrefix = "arXiv",
    primaryClass = "hep-ph",
    doi = "10.1103/9dgl-l9qs",
    journal = "Phys. Rev. D",
    volume = "113",
    number = "5",
    pages = "054033",
    year = "2026"
}

@article{greif2019importance,
  title={Importance of initial and final state effects for azimuthal correlations in p+ Pb collisions},
  author={Greif, Moritz and Greiner, Carsten and Schenke, Bj{\"o}rn and Schlichting, S{\"o}ren and Xu, Zhe},
  journal={Nuclear Physics A},
  volume={982},
  pages={491--494},
  year={2019},
  publisher={Elsevier}
}

@article{kurkela2019flow,
  title={Flow in AA and pA as an interplay of fluid-like and non-fluid like excitations},
  author={Kurkela, Aleksi and Wiedemann, Urs Achim and Wu, Bin},
  journal={The European Physical Journal C},
  volume={79},
  number={11},
  pages={965},
  year={2019},
  publisher={Springer}
}

@article{zhao20233d,
  title={{3D} structure of anisotropic flow in small collision systems at energies available at the {BNL} Relativistic Heavy Ion Collider},
  author={Zhao, Wenbin and Ryu, Sangwook and Shen, Chun and Schenke, Bj{\"o}rn},
  journal={Physical Review C},
  volume={107},
  number={1},
  pages={014904},
  year={2023},
  publisher={APS}
}

@article{nugara2025far,
  title={Far-from-equilibrium attractors with Full Relativistic Boltzmann approach in 3+ 1D: moments of distribution function and anisotropic flows $v_n$},
  author={Nugara, Vincenzo and Greco, Vincenzo and Plumari, Salvatore},
  journal={The European Physical Journal C},
  volume={85},
  number={3},
  pages={1--15},
  year={2025},
  publisher={Springer}
}

@article{SUN2019134933,
title = {Impact of Glasma on heavy quark observables in nucleus-nucleus collisions at LHC},
journal = {Physics Letters B},
volume = {798},
pages = {134933},
year = {2019},
issn = {0370-2693},
doi = {https://doi.org/10.1016/j.physletb.2019.134933},
url = {https://www.sciencedirect.com/science/article/pii/S0370269319306550},
author = {Yifeng Sun and Gabriele Coci and Santosh Kumar Das and Salvatore Plumari and Marco Ruggieri and Vincenzo Greco},
}

@article{PhysRevD.98.094024,
  title = {Cathode tube effect: Heavy quarks probing the glasma in $p$-Pb collisions},
  author = {Ruggieri, Marco and Das, Santosh K.},
  journal = {Phys. Rev. D},
  volume = {98},
  issue = {9},
  pages = {094024},
  numpages = {9},
  year = {2018},
  month = {Nov},
  publisher = {American Physical Society},
  doi = {10.1103/PhysRevD.98.094024},
  url = {https://link.aps.org/doi/10.1103/PhysRevD.98.094024}
}

@article{PhysRevLett.113.232301,
  title = {Measurement of Prompt $D$-Meson Production in $p\text{\ensuremath{-}}\mathrm{Pb}$ Collisions at $\sqrt{{s}_{NN}}=5.02\text{ }\text{ }\mathrm{TeV}$},
  collaboration = {ALICE Collaboration},
  journal = {Phys. Rev. Lett.},
  volume = {113},
  issue = {23},
  pages = {232301},
  numpages = {11},
  year = {2014},
  month = {Dec},
  publisher = {American Physical Society},
  doi = {10.1103/PhysRevLett.113.232301},
  url = {https://link.aps.org/doi/10.1103/PhysRevLett.113.232301}
}

@article{PhysRevLett.134.172301,
  title = {Heavy-Flavor Angular Correlations as a Direct Probe of the Glasma},
  author = {Avramescu, Dana and Greco, Vincenzo and Lappi, Tuomas and M\"antysaari, Heikki and M\"uller, David},
  journal = {Phys. Rev. Lett.},
  volume = {134},
  issue = {17},
  pages = {172301},
  numpages = {7},
  year = {2025},
  month = {Apr},
  publisher = {American Physical Society},
  doi = {10.1103/PhysRevLett.134.172301},
  url = {https://link.aps.org/doi/10.1103/PhysRevLett.134.172301}
}

@article{mrowczynski2018heavy,
  title={Heavy quarks in turbulent QCD plasmas},
  author={Mr{\'o}wczy{\'n}ski, Stanis{\l}aw},
  journal={The European Physical Journal A},
  volume={54},
  number={3},
  pages={43},
  year={2018},
  publisher={Springer}
}

@book{rivas2012open,
  title={Open quantum systems},
  author={Rivas, Angel and Huelga, Susana F},
  volume={10},
  year={2012},
  publisher={Springer}
}

@article{Brambilla:2023hkw,
    author = "Brambilla, Nora and Escobedo, Miguel {\'A}ngel and Islam, Ajaharul and Strickland, Michael and Tiwari, Anurag and Vairo, Antonio and Vander Griend, Peter",
    title = "{Regeneration of bottomonia in an open quantum systems approach}",
    eprint = "2302.11826",
    archivePrefix = "arXiv",
    primaryClass = "hep-ph",
    reportNumber = "TUM-EFT 178/23, FERMILAB-PUB-23-060-V, TUM-EFT 178/23; FERMILAB-PUB-23-060-V",
    doi = "10.1103/PhysRevD.108.L011502",
    journal = "Phys. Rev. D",
    volume = "108",
    number = "1",
    pages = "L011502",
    year = "2023"
}

@article{Brambilla:2020qwo,
    author = "Brambilla, Nora and Escobedo, Miguel {\'A}ngel and Strickland, Michael and Vairo, Antonio and Vander Griend, Peter and Weber, Johannes Heinrich",
    title = "{Bottomonium suppression in an open quantum system using the quantum trajectories method}",
    eprint = "2012.01240",
    archivePrefix = "arXiv",
    primaryClass = "hep-ph",
    reportNumber = "TUM-EFT 140/20; HU-EP-20/36-RTG",
    doi = "10.1007/JHEP05(2021)136",
    journal = "JHEP",
    volume = "05",
    pages = "136",
    year = "2021"
}

@article{yao2021open,
  title={Open quantum systems for quarkonia},
  author={Yao, Xiaojun},
  journal={International Journal of Modern Physics A},
  volume={36},
  number={20},
  pages={2130010},
  year={2021},
  publisher={World Scientific}
}

@article{schenke2020running,
  title={Running the gamut of high energy nuclear collisions},
  author={Schenke, Bjoern and Shen, Chun and Tribedy, Prithwish},
  journal={Physical Review C},
  volume={102},
  number={4},
  pages={044905},
  year={2020},
  publisher={APS}
}

@article{mantysaari2016evidence,
  title={Evidence of strong proton shape fluctuations from incoherent diffraction},
  author={M{\"a}ntysaari, Heikki and Schenke, Bj{\"o}rn},
  journal={Physical review letters},
  volume={117},
  number={5},
  pages={052301},
  year={2016},
  publisher={APS}
}

@article{rezaeian2013analysis,
  title={Analysis of combined HERA data in the Impact-Parameter dependent Saturation model},
  author={Rezaeian, Amir H and Siddikov, Marat and Van de Klundert, Merijn and Venugopalan, Raju},
  journal={Physical Review D—Particles, Fields, Gravitation, and Cosmology},
  volume={87},
  number={3},
  pages={034002},
  year={2013},
  publisher={APS}
}

@article{Brambilla:2016wgg,
    author = "Brambilla, Nora and Escobedo, Miguel A. and Soto, Joan and Vairo, Antonio",
    title = "{Quarkonium suppression in heavy-ion collisions: an open quantum system approach}",
    eprint = "1612.07248",
    archivePrefix = "arXiv",
    primaryClass = "hep-ph",
    reportNumber = "ICCUB-16-044, TUM-EFT-55-14",
    doi = "10.1103/PhysRevD.96.034021",
    journal = "Phys. Rev. D",
    volume = "96",
    number = "3",
    pages = "034021",
    year = "2017"
}

@book{carmichael2013statistical,
  title={Statistical methods in quantum optics 1: master equations and Fokker-Planck equations},
  author={Carmichael, Howard J},
  year={2013},
  publisher={Springer Science \& Business Media}
}

@article{PhysRevD.49.2233,
  title = {Computing quark and gluon distribution functions for very large nuclei},
  author = {McLerran, Larry and Venugopalan, Raju},
  journal = {Phys. Rev. D},
  volume = {49},
  issue = {5},
  pages = {2233--2241},
  numpages = {0},
  year = {1994},
  month = {Mar},
  publisher = {American Physical Society},
  doi = {10.1103/PhysRevD.49.2233},
  url = {https://link.aps.org/doi/10.1103/PhysRevD.49.2233}
}

@article{oliva2025melting,
  title={Melting of cc and bb pairs in the pre-equilibrium stage of proton-nucleus collisions at the Large Hadron Collider},
  author={Oliva, Lucia and Parisi, Gabriele and Greco, Vincenzo and Ruggieri, Marco},
  journal={Physical Review D},
  volume={112},
  number={1},
  pages={014008},
  year={2025},
  publisher={APS}
}

@article{parisi2025anisotropic,
  title={Anisotropic fluctuations of momentum and angular momentum of heavy quarks in the pre-equilibrium stage of p A collisions at the LHC},
  author={Parisi, Gabriele and Greco, Vincenzo and Ruggieri, Marco},
  journal={Physical Review D},
  volume={112},
  number={7},
  pages={074030},
  year={2025},
  publisher={APS}
}

@article{fukushima2012evolving,
  title={The evolving glasma},
  author={Fukushima, Kenji and Gelis, Francois},
  journal={Nuclear Physics A},
  volume={874},
  pages={108--129},
  year={2012},
  publisher={Elsevier}
}

@article{schenke2012event,
  title={Event-by-event gluon multiplicity, energy density, and eccentricities in ultrarelativistic heavy-ion collisions},
  author={Schenke, Bjoern and Tribedy, Prithwish and Venugopalan, Raju},
  journal={Physical Review C—Nuclear Physics},
  volume={86},
  number={3},
  pages={034908},
  year={2012},
  publisher={APS}
}

@article{yang1954conservation,
  title={Conservation of isotopic spin and isotopic gauge invariance},
  author={Yang, Chen-Ning and Mills, Robert L},
  journal={Physical review},
  volume={96},
  number={1},
  pages={191},
  year={1954},
  publisher={APS}
}

@article{krasnitz1999non,
  title={Non-perturbative computation of gluon mini-jet production in nuclear collisions at very high energies},
  author={Krasnitz, Alex and Venugopalan, Raju},
  journal={Nuclear Physics B},
  volume={557},
  number={1-2},
  pages={237--270},
  year={1999},
  publisher={Elsevier}
}

@article{pooja2024cc,
  title={cc{\={}} and bb{\={}} suppression in the glasma},
  author={Pooja and Jamal, Mohammad Yousuf and Bhaduri, Partha Pratim and Ruggieri, Marco and Das, Santosh K},
  journal={Physical Review D},
  volume={110},
  number={9},
  pages={094018},
  year={2024},
  publisher={APS}
}

@phdthesis{parisi2026heavy,
    author = "Parisi, Gabriele",
    title = "{Heavy Quarks in the initial stages of Proton-Ion Collisions}",
    eprint = "2601.13076",
    archivePrefix = "arXiv",
    primaryClass = "hep-ph",
    school = "Catania U.",
    month = "11",
    year = "2025"
}

@article{wong1970field,
  title={Field and particle equations for the classical Yang-Mills field and particles with isotopic spin},
  author={Wong, SK},
  journal={Il Nuovo Cimento A (1965-1970)},
  volume={65},
  number={4},
  pages={689--694},
  year={1970},
  publisher={Springer}
}

@misc{data_folder,
    note = {Binu Muraleedharan Nair (2026). Heavy Quarks in Glasma using OQS approach [Data set]. Zenodo. \url{https://doi.org/10.5281/zenodo.20486605}}
}

@article{LAPPI200611,
title = {Energy density of the glasma},
journal = {Physics Letters B},
volume = {643},
number = {1},
pages = {11-16},
year = {2006},
issn = {0370-2693},
doi = {https://doi.org/10.1016/j.physletb.2006.10.017},
url = {https://www.sciencedirect.com/science/article/pii/S0370269306012925},
author = {T. Lappi}
}

\end{document}